\documentclass[11pt,a4paper]{article}
\usepackage[T1]{fontenc}
\usepackage[utf8]{inputenc}
\usepackage[margin=26mm,top=26mm,bottom=28mm,footskip=13mm]{geometry}
\usepackage{newtxtext}
\usepackage{mathtools,amsthm}
\usepackage{newtxmath}
\usepackage{microtype}
\usepackage{booktabs}
\usepackage{tikz}
\usetikzlibrary{arrows.meta,positioning,calc}
\usepackage[font=small,labelfont=bf]{caption}
\usepackage[numbers,sort&compress]{natbib}
\usepackage{xurl}
\usepackage{hyperref}
\usepackage{bookmark}
\definecolor{linkblue}{RGB}{19,63,103}
\hypersetup{
  pdftitle={Diophantus Strikes Back: Undecidability of Bag Containment},
  pdfauthor={George Konstantinidis, Xinzhuo Li, Fabio Mogavero},
  pdfkeywords={bag semantics, conjunctive queries, query containment, information inequalities, undecidability},
  colorlinks=true,allcolors=linkblue
}
\newcommand{\Description}[1]{}
\theoremstyle{definition}
\newtheorem{theorem}{Theorem}[section]
\newtheorem{lemma}[theorem]{Lemma}
\newtheorem{proposition}[theorem]{Proposition}
\newtheorem{corollary}[theorem]{Corollary}
\newtheorem{definition}[theorem]{Definition}
\newtheorem{example}{Example}

\newcommand{\bb}{\mathrm{bb}}
\newcommand{\bs}{\mathrm{bs}}
\newcommand{\sqbb}{\sqsubseteq_{\bb}}
\newcommand{\sqbs}{\sqsubseteq_{\bs}}
\newcommand{\degc}{\operatorname{deg}}
\newcommand{\cce}{\textup{co-c.e.}}

\newif\ifwithiip
\withiiptrue

\title{Diophantus Strikes Back:\\Undecidability of Bag Containment}
\author{George Konstantinidis\textsuperscript{1}\qquad
        Xinzhuo Li\textsuperscript{1}\qquad
        Fabio Mogavero\textsuperscript{2}}
\date{}
\newcommand{\email}[1]{\href{mailto:#1}{\texttt{#1}}}
\makeatletter
\renewcommand{\maketitle}{%
  \begin{center}
    {\fontsize{21}{25}\selectfont\bfseries \@title\par}
    \vspace{1.25em}
    {\large \@author\par}
    \vspace{0.8em}
    {\small
    \textsuperscript{1}University of Southampton, Southampton, United Kingdom\\[1pt]
    \email{g.konstantinidis@soton.ac.uk}\qquad \email{xinzhuo.li@soton.ac.uk}\\[5pt]
    \textsuperscript{2}Università degli Studi di Napoli Federico II, Napoli, Italy\\[1pt]
    \email{fabio.mogavero@unina.it}\par}
  \end{center}}
\makeatother

\begin{document}
\maketitle
\begin{abstract}
Under bag semantics, a conjunctive query (CQ) is contained in another
if, on every finite database instance, each answer occurs at least as
many times in the containing query as in the containee.
Undecidability has been established for unions of CQs, for CQs with
disequalities, and even for variants in which two CQs are compared after
scaling the multiplicity of the containee. For the exact comparison of
two CQs, decidability has remained open for more than thirty years.
We prove that bag containment of CQs is undecidable under both
bag-set and bag-bag semantics. In fact, it is complete for the
co-computably enumerable sets even for acyclic Boolean CQs without
constants. If cycles are allowed, a single binary relation suffices.

While several decidable cases reduce to
comparing a monomial with a polynomial, we show how undecidability
can arise even when both sides are monomials. Our construction
starts from a conjunction of one atom on distinct variables and
further atoms on subsets of these variables. The containee takes
variable-disjoint copies of the conjunction, whereas the containing
query joins the copies in a star on chosen sets of variables and
adds one occurrence of each further atom on fresh variables.
By taking direct powers we show that containment for these pairs
holds exactly when one product of projection sizes is at least
another on every non-empty finite relation in which the tuples of
each projection have equal degree, i.e., equally many extensions
to full rows. Although fractional edge covers decide this comparison
in polynomial time over arbitrary relations, the restriction to
equal degrees makes the problem undecidable. The ratio of the
sizes of two nested projections, which in general gives only an
average, now counts the extensions of \emph{each} tuple. We use these counts to
encode a Turing machine computation so that a counterexample with
equal degrees exists exactly when the machine halts.
\ifwithiip
Taking logarithms of the two monomials yields a single unconditional
linear inequality in the joint entropies of a uniformly chosen row.
Every such inequality with integer coefficients arises from a choice
of projections and joins, and validity on relations with equal degrees
suffices for validity on all finite joint distributions. We thus also
settle the information inequality problem (IIP), proving it
complete for the co-computably enumerable sets.
\fi

\end{abstract}

\section{Introduction}\label{sec:introduction}

Under set semantics, containment of a conjunctive query (CQ) $q$ in
a CQ $p$ asks whether every answer to $q$ on every database instance
is also an answer to $p$. Chandra and Merlin~\cite{CM77} characterised
containment by the existence of a homomorphism from the
\emph{containing query} $p$ into the \emph{containee} $q$ preserving
their heads. In SQL several matches may give the same answer, which
must then occur at least as often in $p$ as in $q$. Under \emph{bag-set
semantics} the input relations are sets, whereas under \emph{bag-bag
semantics} each match is weighted by the product of the multiplicities
of the facts it uses.

The decidability of both variants has remained open since the work
of Chaudhuri and Vardi~\cite{CV93}, more than thirty years ago.
The connection between query multiplicities and polynomials over
the natural numbers led to undecidability results for unions of
CQs~\cite{IR95} and for CQs with disequalities~\cite{JKV06}.
Even for two Boolean CQs, Marcinkowski and Orda~\cite[Theorem~2]{MO24}
proved that it is undecidable, given $q,p$ and natural numbers $a,b$,
whether $a q(I)\le p(I)+b$ on every finite set instance $I$.
Marcinkowski and Ostropolski-Nalewaja~\cite[Theorem~3]{MO25}
obtained undecidability of $(1+\varepsilon)q(I)\le p(I)$ for
every fixed rational $\varepsilon>0$ over set instances interpreting
two designated constants by distinct values. We settle the exact
comparison $q(I)\le p(I)$.

\begin{theorem}\label{thm:main}
Under both bag-set and bag-bag semantics, containment of conjunctive
queries is complete for the co-computably enumerable (\cce{}) sets
under computable many-one reductions. This holds even for pairs of acyclic
Boolean conjunctive queries without constants.
\end{theorem}

The schema is part of the input, with no fixed arity bound.
If we allow cycles, a single binary relation suffices
(Corollary~\ref{cor:binary}, using the schema reduction idea
of~\cite{JKV06}). Membership in \cce{} follows by enumerating
finite instances in search of a counterexample.

\ifwithiip
The information-theoretic approach restricts the containing query
and leaves the containee arbitrary. Building on the use of entropy to compare homomorphism
counts~\cite{KR11}, Abo Khamis, Kolaitis, Ngo and
Suciu~\cite[Theorem~3.2]{AKKNS} proved that bag-set containment of
Boolean CQs into acyclic ones is many-one equivalent to Max-IIP.
This problem asks whether the maximum of a finite list of integer
linear forms in joint entropies is non-negative on every finite
joint distribution. With a single form this is the
\emph{information inequality problem} (IIP), whose decidability was
left open in~\cite{DIP20}. We prove IIP \cce-complete
(Theorem~\ref{thm:information}).

\fi
The Diophantine approach restricts the containee and leaves the
containing query arbitrary. On canonical instances the multiplicities
reduce to a monomial and a polynomial, respectively. To solve the
resulting monomial--polynomial inequality (MPI) we need to know
which parameter values can occur together.
For projection-free containees the parameters can be chosen
independently~\cite{KM19}. For join-on-free and join-uniform
containees~\cite{KM25,KLM26}, a finite closure under unification
accounts for shared facts and imposes constraints on the parameters.

To prove Theorem~\ref{thm:main}, we choose both queries together
so that they are acyclic. We use direct powers to reduce containment
for these pairs to comparing two monomials in the projection sizes
of one relation. The choice of projections
comes from a difficulty with shared facts.

A Boolean CQ is \emph{hierarchical} if the sets of atom occurrences
of any two variables are nested or disjoint~\cite[Definition~1.2]{DS07}.
When these sets intersect without either containing the other, the
variables \emph{cross}. Separating the
assignments to one variable may then destroy the sharing of facts
induced by the other. For instance, in the hierarchical conjunction
$\mathsf R(x,y,z)\wedge\mathsf T_1(x,y)$ we can record how many
values of $z$ extend each pair satisfying $\mathsf T_1$ to a row of
$\mathsf R$. Adding one atom gives
\begin{equation}\label{eq:row}
 \mathsf R(x,y,z)\wedge \mathsf T_1(x,y)\wedge \mathsf T_2(y,z),
\end{equation}
where $x$ and $z$ cross at $\mathsf R$. Writing $abc$ for $(a,b,c)$,
consider the two relations
\[
 U_1=\{000,100\},\qquad U_2=\{000,101\}.
\]
In each case we set $\mathsf R$ to the given relation and
$\mathsf T_1,\mathsf T_2$ to its respective projections.
The $xy$-tuples $00$ and $10$ each have one extension in either
relation. The two rows share a $\mathsf T_2$-fact in $U_1$ but use
distinct facts in $U_2$, so an independent atom $\mathsf T_2(w,t)$
has one match in the first instance and two in the second
(Example~\ref{ex:sharing}).

We therefore work with the full relation of rows satisfying
the conjunction and use its projection sizes as parameters.
Write $F(x,y,z)$ for~\eqref{eq:row}. The containee $q$ consists
of three variable-disjoint copies of $F$.

In the containing query $p$, the first copy is the centre of a star
and the other two are its arms. Adding one occurrence of each
$\mathsf T_i$ on fresh variables gives
\[
 p()\leftarrow F(x,y,z)\wedge F(x',y,z')\wedge F(x,y,z)
              \wedge\mathsf T_1(u,v)\wedge\mathsf T_2(w,t).
\]
The first arm shares only $y$ with the centre. The second repeats
all three atoms of the centre, so its row is fixed, whereas the
third copy in $q$ is free to choose any row satisfying $F$.
Under bag-bag semantics the repeated atoms contribute the weight
of the central row a second time.

In general, $F$ consists of an $\mathsf R$-atom of arbitrary arity
and one $\mathsf T_i$-atom for each column set in a list
$A_1,\ldots,A_k$ (here $xy,yz$). A second list $B_1,\ldots,B_n$
(here $y,xyz$) specifies the joins. Both queries contain $n+1$
copies of $F$, variable-disjoint in $q$. In $p$, arm $j$ shares
with the centre exactly the variables on $B_j$ and uses fresh
variables elsewhere. Once the central row is fixed, the arms
choose their rows independently. Each $\mathsf T_i$ also occurs
once on fresh variables in $p$.

For the star above, take the five rows $\{000,010,011,110,111\}$
adapted from Balister and Bollob\'as~\cite[Figure~2]{BB12} as
$\mathsf R$ and interpret $\mathsf T_1,\mathsf T_2$ by its projections
on $xy$ and $yz$, respectively. The \emph{degree} of a projected
tuple is the number of rows extending it. The values $y=0$ and
$y=1$ have degrees one and four, giving the centre and the first
arm $1^2+4^2=17$ ordered pairs of rows. The projections on $xy$
and $yz$ each contain three tuples, so the two independent atoms
give $p$ a total of $17\cdot3\cdot3=153$ matches, whereas the three
independent copies in $q$ give $5^3=125$.

The ratio of the projection sizes on $xyz$ and $y$ is the
average degree $5/2$. It gives both $y$-values equal weight, yet
four of the five central rows select $y=1$. Using
$5/2$ for each central row would give $5\cdot(5/2)=12.5$ pairs
and hence only $112.5$ matches for $p$, reversing the comparison.

Lemma~\ref{lem:canon} shows that whenever containment fails for one
of our pairs, it fails on a set instance where the number of
choices for each arm is independent of the central row. The
average is then exact. We obtain equal degrees by selecting rows
from a direct power.
In the fifth power, a sequence of five rows gives one row of
strings, read down the columns.
\[
 \begin{array}{c@{\qquad}ccc}
 \text{Position} & x & y & z\\
 \midrule
 1 & 0 & 0 & 0\\
 2 & 0 & 1 & 0\\
 3 & 0 & 1 & 1\\
 4 & 1 & 1 & 0\\
 5 & 1 & 1 & 1\\
 \midrule
 \text{String} & 00011 & 01111 & 00101
 \end{array}
\]
Of the $5^5$ sequences we keep the $5!=120$ that use each row
exactly once. Every $y$-string still has one zero and four ones.
The position of the zero fixes the position of $000$, leaving
the other four rows free to permute. Each of the five $y$-strings
therefore has $4!=24$ extensions.

In general, fix how often each full row occurs in a sequence and
keep all orderings with those counts. Any two retained sequences
differ by a permutation of positions. Given two tuples in a projection,
extend each to a retained sequence. A permutation taking one sequence
to the other acts on all columns together and preserves the set of
retained sequences, so it pairs the extensions of the two tuples
one for one. A relation is \emph{totally uniform}~\cite[Definition~4.8]{AKKNS}
if the degrees agree within each projection.

To preserve a failure of containment we must also keep enough rows.
Let $U_{\mathrm{match}}$ consist of the rows satisfying the conjunction.
Grouping sequences in its $t$-th power by how often each row occurs
gives at most $(t+1)^{|U_{\mathrm{match}}|}$ classes.
On set instances, keeping a largest class and its projections costs
$q$ at most a polynomial factor in $t$ and can only decrease $p$.
On a counterexample the ratio of multiplicities grows exponentially
under direct powers, absorbing the loss.

On bags we keep a class of maximum total weight. The weight of
a sequence is the product of the multiplicities of the facts
matched by its rows, so it is constant within a class. For matches
using the retained rows, this weight occurs $n+1$ times in each
query, once per copy of the conjunction. Since the independent
atoms in $p$ contribute factors of at least one, the common weights
cancel in the comparison.

For a relation $U$ let $[A]_U=|\pi_A U|$ count its distinct tuples
on columns $A$. When $U$ is totally uniform, the average
$|U|/[A]_U$ is the degree of \emph{each} such tuple. With
$\mathsf R=U$ and $\mathsf T_i=\pi_{A_i}U$, the centre has $|U|$
choices, arm $j$ has $|U|/[B_j]_U$ and the independent
$\mathsf T_i$-atom has $[A_i]_U$.

Cancelling $|U|^{n+1}$ on both sides gives the following
\emph{monomial--monomial inequality} (MMI). Under either bag
semantics, containment for our pairs holds exactly when the MMI
holds on every non-empty finite totally uniform relation $U$
(Corollary~\ref{cor:arithmetic}).
\[
            \prod_i [A_i]_U\ \ge\ \prod_j [B_j]_U .
\]
\ifwithiip
For a uniformly chosen row of such a relation, the logarithm of
each projection size is the entropy of the projected row. Taking
logarithms therefore gives a single linear information inequality.
\fi

In our example the two independent atoms give $[xy][yz]$ on the
left. The first arm contributes $[y]$ and the second $[xyz]$ on
the right, so the MMI reads $[xy][yz]\ge[y][xyz]$.
The original five rows give $3\cdot3<2\cdot5$. To see why the
sizes mislead, fix $y$. Each pair of an $xy$-tuple and a $yz$-tuple
determines at most one row, so the product of the two tuple counts
bounds the number of rows. The bound holds for each $y$ but fails
if we average the three counts separately,
\[
   1\le 1\cdot1\quad(y=0),\qquad 4\le 2\cdot2\quad(y=1),\qquad
   \frac52>\frac32\cdot\frac32 .
\]
On a totally uniform relation every $y$ has the average counts.
Hence the MMI holds and $q$ is contained in $p$
(Section~\ref{sec:projections}).

Validity of MMIs over arbitrary relations admits a polynomial-time
test by fractional edge covers (Proposition~\ref{prop:arbitrary}).
Restricting the comparison to totally uniform relations makes
validity undecidable (Theorem~\ref{thm:mmi}).

To prove Theorem~\ref{thm:mmi} we encode a Turing machine
computation in the two lists of projections. The lists have to be fixed before
we know how long the machine will run. We represent each configuration
by a word of matrices and each rule by equations between products.
At each step the equations put two copies of the current product
on the diagonal of a block triangular matrix. This matrix factors
through the next product, whose rank is therefore at least twice
that of the current one.
An infinite run forces the initial rank
to vanish in every finite dimension, whereas a halting run admits
a finite solution of positive initial rank.

To read the rank from a relation, let the columns $X_i$ range
freely over a finite binary vector space. For a matrix $A$ we add
a column giving the label $X_j-AX_i$ on the edge from $X_i$ to $X_j$.
The resulting rows form a linear subspace. Translation by the
difference of two rows pairs the extensions of their projections,
so the relation is totally uniform. With the target $X_j$ fixed,
the possible labels form a translate of the image of $A$, so there
are $2^{\operatorname{rank} A}$ of them. Doubling the rank thus
squares the number of labels.

On a non-halting input the MMI must hold on \emph{every} totally
uniform relation, including those where the equations fail.
The same reasoning that counted the choices for an arm now tells
us how much freedom an equation leaves. Suppose columns $B$ should
determine a label in column $S$. By total uniformity each tuple in
$\pi_B U$ admits exactly $[B\cup\{S\}]_U/[B]_U$ distinct labels.
This ratio is one precisely when $B$ determines the label.
We include these counts in a product of projection ratios.
Our MMI asks whether a power of this product bounds the initial
label count at a fixed target.
On a matrix solution all the ratios are one, so the positive
initial rank on a halting input gives a counterexample.

Suppose now that a relation violates the MMI on a non-halting input.
The ratio of the right-hand side to the left exceeds one, so
after finitely many squarings it exceeds the number of rows.
Following the run for that many steps may require products for
which the relation has no columns.
We supply them by copying entries from selected rows, using direct
powers to preserve the strict violation (Section~\ref{sec:products}).
Each use of an equation may introduce an extra factor. The words
grow at most linearly with the number of steps. By evaluating them
on balanced trees we keep the exponent of the loss incurred at
step $j$ polynomial in $j$. Since $j$ squarings multiply the initial
exponent by $2^j$, we can compute one exponent for the MMI that
covers the losses over every finite prefix
(Section~\ref{sec:growth}). One column would then have
more distinct values than there are rows.
\ifwithiip

Every instance of IIP arises from such a star. A positive term
specifies a $\mathsf T_i$-atom and a negative term a join, with
repetitions accounting for the integer coefficients. Whenever a
finite joint distribution violates the inequality, some totally
uniform relation witnesses the violation~\cite{Chan01}. In
Section~\ref{sec:information} we again take all orderings of a sequence,
choosing the relative frequency of each joint outcome to approximate
its probability. Thus containment for these pairs under either bag
semantics is equivalent to IIP
(Theorem~\ref{thm:canonical}). Reading the two lists from the hard
instances gives our second result.

\begin{theorem}\label{thm:information}
The information inequality problem (IIP) is \cce-complete.
More precisely, from an input $x$ to a fixed universal Turing machine
$\mathcal M$ one can compute an integer linear form $\Phi_x$ in the
joint entropies of a tuple $X$ of random variables, measured in bits.
If $\mathcal M$ runs forever on $x$, then $\Phi_x(H_X)\ge0$ for
the entropy vector $H_X$ of every finite joint distribution of $X$.
If it halts, then $\Phi_x(H_X)\le-1$ for some binary linear distribution,
i.e., the joint distribution of linear images of a common uniform vector
over the two-element field $\mathbb F_2$.
\end{theorem}

The gap of at least one bit comes from a set instance $I$ with
$q(I)\ge2p(I)>0$. In the conditional problem proved undecidable by
Li~\cite{Li23}, the equations can be imposed as hypotheses. On a
non-halting input our unconditional inequality must hold even for
distributions that violate them.
\fi
The construction also yields \cce-completeness for linear rank
inequalities over each fixed finite field (Corollary~\ref{cor:rank}).

\ifwithiip
Since a maximum can have just one term, Theorem~\ref{thm:information}
implies undecidability of Max-IIP and hence of general bag-set
containment by~\cite[Theorem~3.2]{AKKNS}. The reduction of Jayram,
Kolaitis and Vee~\cite[Theorem~1]{JKV06} extends this conclusion
to bag-bag containment. Our construction uses the same acyclic pair
for both semantics.

\fi
When two inclusion chains cover the projections $A_i$ of the
containee, two rows suffice to witness every failure. This gives
a polynomial-time test even for arbitrary joins $B_j$
(Proposition~\ref{prop:grid}). In the containing query the shape
of the star lets us control the overlaps.
\ifwithiip
In~\cite[Example~5.4]{AKKNS} two negative terms of an inequality
are represented by overlaps along a path. Here each negative term
specifies one overlap with the centre.
\fi
For bag-set containment,
Abo Khamis et al.~\cite[Theorem~3.3]{AKKNS} proved decidability
for arbitrary Boolean containees and chordal containing queries
admitting a junction tree whose adjacent maximal cliques share at
most one variable. Grouping columns in our stars gives undecidability
under both semantics with intersections of size at most two
(Corollary~\ref{cor:two}).

Sections~\ref{sec:preliminaries} and~\ref{sec:projections} derive the
two monomials and study their admissible valuations.
Section~\ref{sec:machine} encodes computations by matrix equations.
Sections~\ref{sec:products} and~\ref{sec:growth} turn the equations
into an MMI, proving Theorem~\ref{thm:main} and the result for
linear ranks.
\ifwithiip
The same two lists yield Theorem~\ref{thm:information} in
Section~\ref{sec:information}.
\fi
Appendix~\ref{app:tables} gives the proofs for arbitrary relations
and for projections covered by one or two chains.
Appendix~\ref{app:machine} details the tape rules, and
Appendix~\ref{app:restrictions} gives the constructions for
Corollaries~\ref{cor:two} and~\ref{cor:binary}.

\section{Bag Containment and Canonical Instances}\label{sec:preliminaries}

\subsection{Two ways of joining the same atoms}\label{sec:pair}

A finite schema assigns an arity to each relation symbol. Over a
countably infinite domain, a finite bag instance $I$ assigns a
natural multiplicity $I(f)$ to each fact $f$. The facts of positive
multiplicity form the finite support of $I$. In a set instance
each fact in the support has multiplicity one.

A CQ has an ordered head tuple and a body of relational atom occurrences
$\alpha_1,\ldots,\alpha_\ell$. Arguments in the head and body may be
variables or constants, with repetitions allowed. All variables occur
in the body, and those absent from the head are existentially quantified.
Identical atoms at different positions contribute separately to the
multiplicity of a match, even when mapped to the same fact.
A \emph{match} is a homomorphism to the support of $I$, assigning a value
to each variable, fixing constants and sending every atom occurrence
to a fact of positive multiplicity. For an answer tuple $\mathbf a$, its multiplicity is
\[
 q(I,\mathbf a)=\sum_{\nu}\prod_{i=1}^{\ell}I(\nu(\alpha_i)),
\]
where $\nu$ ranges over matches mapping the head to $\mathbf a$.
On set instances the multiplicity is simply the number of matches.

For queries of equal head arity, $q\sqbb p$ means that
$q(I,\mathbf a)\le p(I,\mathbf a)$ for every finite bag instance $I$
and every answer tuple $\mathbf a$. For $q\sqbs p$ the quantification
ranges over set instances. A Boolean CQ has empty head, and we write
$q(I)$ for the multiplicity of the empty tuple. A CQ is \emph{acyclic}
if its atom occurrences admit a join tree, i.e., a tree in which the
occurrences containing any given variable form a connected subtree.

Our construction uses two lists $A_1,\ldots,A_k$ and
$B_1,\ldots,B_n$ of non-empty subsets of a finite non-empty
ordered set $V$ of columns. Either list may be empty and may
contain repetitions.
The schema consists of a relation symbol $\mathsf R$ of arity $|V|$ and a distinct
symbol $\mathsf T_i$ of arity $|A_i|$ for each position $i$ in the first list.

For a tuple $\mathbf x$ of distinct variables indexed by $V$, we write
\[
 F(\mathbf x)= \mathsf R(\mathbf x)\wedge
       \bigwedge_{i=1}^k \mathsf T_i(\mathbf x_{A_i}).
\]
Here $\mathbf x_A$ lists the variables in $A$ in column order.
An instance interprets $\mathsf R$ and the $\mathsf T_i$ independently. A
\emph{matching row} is a tuple of $\mathsf R$ satisfying $F$, so its
projection onto $A_i$ belongs to $\mathsf T_i$ for every $i$. The list
of $A_i$ thus specifies which facts a row must match. The $B_j$
specify which values two rows must share. For the remainder of this
section and Section~\ref{sec:projections} we study the following
queries, each built from $m=n+1$ copies of $F$.
\begin{equation}\label{eq:pair}
\begin{aligned}
 \text{Containee}\qquad q()&\leftarrow
      \bigwedge_{j=0}^n F(\mathbf x^j),\\
 \text{Containing query}\qquad p()&\leftarrow
      F(\mathbf y)\ \wedge\ \bigwedge_{j=1}^n F(\mathbf y^j)
      \ \wedge\ \bigwedge_{i=1}^k \mathsf T_i(\mathbf z^i).
\end{aligned}
\end{equation}
The tuples $\mathbf x^j$ in $q$ are variable-disjoint, whereas in $p$
the copies of $F$ form a star with centre $F(\mathbf y)$. The tuple
$\mathbf y^j$ on arm $j$ agrees with $\mathbf y$ precisely on $B_j$
and uses fresh variables elsewhere, so any variable shared by two arms
also occurs at the centre. Each $\mathbf z^i$ consists of $|A_i|$
distinct fresh variables. If $A_i\subseteq B_j$, the centre and arm
$j$ contain the same $\mathsf T_i$-atom. A match sending it to $f$ contributes
a factor $I(f)^2$, since the product counts both occurrences.
For $B_j=V$ every atom of the arm is repeated in the centre.

Both queries are acyclic. In a join tree each $\mathsf R$-atom can carry
its own $\mathsf T_i$-atoms as leaves. We link the arms to the centre in
$p$ and connect disjoint components arbitrarily.
Mapping every copy of $F$ in $p$ and each independent $\mathsf T_i$-atom to
the first copy in $q$ witnesses containment under set semantics.

For example, let $V=\{x,y\}$, $k=n=1$, $A_1=\{x\}$ and $B_1=\{y\}$. Writing $\mathsf T$ for $\mathsf T_1$ gives
\begin{equation}\label{eq:tiny}
\begin{aligned}
 q() &\leftarrow \mathsf R(x_1,y_1)\wedge \mathsf T(x_1)\wedge \mathsf R(x_2,y_2)\wedge \mathsf T(x_2),\\
 p() &\leftarrow \mathsf R(x_1,y_1)\wedge \mathsf T(x_1)\wedge \mathsf R(x_2,y_1)\wedge \mathsf T(x_2)\wedge \mathsf T(z).
\end{aligned}
\end{equation}
On the set instance $\mathsf R=\{(0,0),(0,1)\}$, $\mathsf T=\{0\}$, choosing the two
rows independently gives $q$ four matches. The join on $y$ forces both copies in $p$
to use the same row, leaving two matches. Adding $\mathsf T(1)$ doubles this
count without affecting $q$, since only $\mathsf T(z)$ can use the new fact.
On any set instance, keeping just the matching rows and their
projections preserves $q(I)$ and can only decrease $p(I)$.

\subsection{Counting extensions of a row}\label{sec:comparison}

For a non-empty finite relation $U$ on $V$, the projection
$\pi_A U=\{v_A:v\in U\}$ contains $[A]_U=|\pi_A U|$ distinct tuples.
In particular, $[\varnothing]_U=1$. We omit the subscript $U$ when
the relation is fixed. In the \emph{canonical instance} $I_U$ we set
$\mathsf R=U$ and $\mathsf T_i=\pi_{A_i}U$ with unit multiplicities,
so every row of $U$ is a matching row.

For $A,B\subseteq V$ and $b\in\pi_B U$, the \emph{degree}
\[
 \degc_U(A\mid B{=}b)=|\{v_A:v\in U,\ v_B=b\}|
\]
counts the distinct tuples on $A$ compatible with $b$~\cite[p.~12:17]{AKKNS}.
Taking $A=V$ counts all full rows extending $b$. Once the centre
chooses a row $v$, each arm $j$ chooses such an extension of
$v_{B_j}$ independently, giving
\begin{equation}\label{eq:raw}
 q(I_U)=|U|^m,\qquad
 p(I_U)=\left(\prod_i [A_i]_U\right)
          \sum_{v\in U}\prod_j\degc_U(V\mid B_j{=}v_{B_j}).
\end{equation}
The sum counts the matches of the star in $p$. The factor
outside the sum counts the choices for the independent $\mathsf T_i$-atoms.

\begin{example}\label{ex:sharing}
For the conjunction~\eqref{eq:row}, let the arms share $x$ and
$xz$, respectively, with the centre, writing $xz$ for $\{x,z\}$
and similarly for other column sets. In both relations
$U_1=\{000,100\}$ and $U_2=\{000,101\}$ from the Introduction, $x$
determines the row, so each choice of the centre fixes both arms.
The independent $\mathsf T_1$-atom has two matches in either instance.
Only the factor for the independent $\mathsf T_2$-atom changes in~\eqref{eq:raw}, giving
\[
 q(I_{U_1})=q(I_{U_2})=2^3,\qquad
 p(I_{U_1})=2\cdot2\cdot1=4,\qquad p(I_{U_2})=2\cdot2\cdot2=8.
\]
\end{example}

\begin{figure}[t]
\centering
\begin{tikzpicture}[x=1cm,y=1cm,font=\small,
  body/.style={draw=black!75,rounded corners=2pt,minimum height=.65cm,minimum width=2.32cm},
  row/.style={body,fill=blue!6!white},arm/.style={body,fill=black!3},
  edge/.style={draw=black!80,line width=.6pt},
  ann/.style={font=\footnotesize,inner sep=1pt,fill=white}]
\node[font=\small\bfseries] at (1.45,1.42) {Matching rows};
\node at (1.45,-.2) {\setlength{\arraycolsep}{3pt}$\begin{array}{ccc|c}
x&y{=}b&z& \degc_U(V\mid y{=}b)\\ \hline
0&0&0&1\\
0&1&0&4\\
0&1&1&4\\
1&1&0&4\\
1&1&1&4
\end{array}$};
\node[font=\small\bfseries] at (6.1,1.42) {The star in $p$};
\node[row] (f) at (6.1,.45) {$F(x,y,z)$};
\node[arm] (g) at (4.7,-1.03) {$F(x',y,z')$};
\node[arm] (h) at (7.5,-1.03) {$F(x,y,z)$};
\draw[edge] (f) -- node[ann,left=1pt] {$y$} (g);
\draw[edge] (f) -- node[ann,right=1pt] {$x,y,z$} (h);
\node[font=\small\bfseries] at (10.9,1.42) {Independent atoms};
\node[arm] at (10.9,.45) {$\mathsf T_1(u,v)$};
\node[arm] at (10.9,-1.03) {$\mathsf T_2(w,t)$};
\node at (1.45,-1.85) {$|U|=5$};
\node at (6.1,-1.85) {$1+4\cdot4=17$};
\node at (10.9,-1.85) {$3\cdot3=9$};
\end{tikzpicture}
\caption{Counting the matches of $p$ in Example~\ref{ex:five}. Edges indicate
the variables shared with the centre. For a central row with $y=b$, the first arm has $\degc_U(V\mid y{=}b)$ choices
and the second has one. Each box labelled $F$ stands for the three atom
occurrences of~\eqref{eq:row}.}
\Description{The five rows have y-degrees one, four, four, four and four.
A centre shares y with one arm and the full tuple with the other. Two
separate projection atoms contribute three choices each.}
\label{fig:star}
\end{figure}
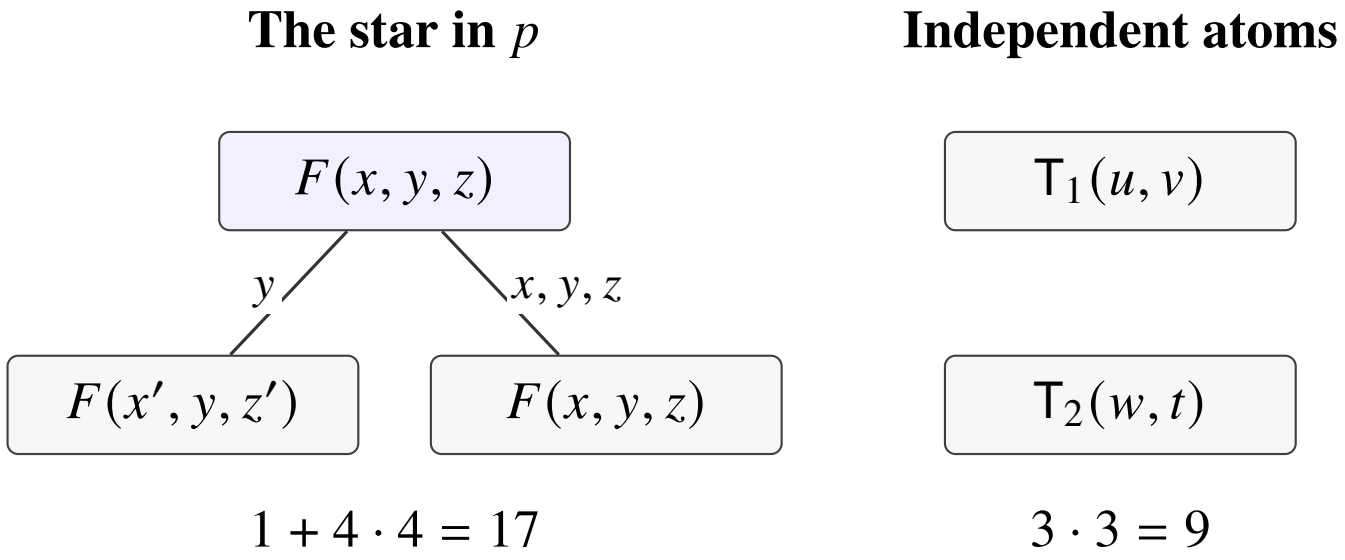

\begin{example}\label{ex:five}
For the five rows of the Introduction, Figure~\ref{fig:star}
shows how the sum and product in~\eqref{eq:raw} count the matches
of $p$ when the arms share $y$ and $xyz$, respectively, with the centre.
\end{example}

A relation $U$ is \emph{totally uniform} if, for each $B\subseteq V$,
every tuple in $\pi_B U$ extends to the same number of full rows.
The $[B]_U$ groups of rows agreeing on $B$ then have size $|U|/[B]_U$
(see~\cite{Chan01} and~\cite[Definition~4.8 and Lemma~4.9]{AKKNS}),
so~\eqref{eq:raw} simplifies to
\begin{equation}\label{eq:count}
 p(I_U)=|U|^m\,\frac{\prod_i [A_i]_U}{\prod_j [B_j]_U} .
\end{equation}
Since $q(I_U)=|U|^m$, the comparison now depends only on the
sizes of projections of a single relation $U$.
It remains to show that equal degrees can be imposed on a
counterexample even when the original instance is a bag.

\subsection{Canonical comparison by direct powers}\label{sec:powers}

For a non-empty finite relation $R$ and $t\ge1$, a row of the direct
power $R^t$ is a sequence of $t$ rows of $R$, read column by column
as a tuple of strings. All orderings of a given sequence form a
\emph{frequency class}. Since the class is determined by how often
each row of $R$ occurs, there are at most $(t+1)^{|R|}$
classes~\cite[Section~3]{BB12}.

\emph{Every frequency class is totally uniform.} Indeed, let $U$ be
such a class and choose two tuples $b,b'\in\pi_B U$. Extend them to
sequences in $U$. Since the two sequences have the same row counts,
some permutation of the $t$ positions takes the first to the second.
Applied to all columns together, this permutation preserves $U$ and
takes $b$ to $b'$. It therefore maps the extensions of $b$ in $U$
bijectively onto those of $b'$.

\begin{lemma}[Canonical comparison]\label{lem:canon}
If $q(I)>p(I)$ on a finite bag
instance $I$, then $q(I_U)>p(I_U)$ for some non-empty finite totally
uniform relation $U$.
\end{lemma}

\begin{proof}
Let $U_{\mathrm{match}}$ be the relation of matching rows on $I$. For $v\in U_{\mathrm{match}}$ let
\begin{equation}\label{eq:weights}
 w_v=I(\mathsf R(v))\prod_i I(\mathsf T_i(v_{A_i})),\qquad N=\sum_{v\in U_{\mathrm{match}}} w_v .
\end{equation}
The $m$ copies of $F$ in $q$ contribute independently, so that
$q(I)=N^m$. In particular, $N>0$.

In the $t$-th direct power $I^{\otimes t}$, values are strings of
length $t$ and the multiplicity of a fact is the product of the
multiplicities of its $t$ coordinate facts. The strings can be encoded
injectively as domain values. For either query, a match in the power
amounts to a choice of a match on $I$ in every coordinate. Its weight
is the product of their weights, whence the two multiplicities on the
power are $q(I)^t$ and $p(I)^t$.

The matching rows of $I^{\otimes t}$ form $U_{\mathrm{match}}^t$.
The weight of a sequence is the product of the corresponding
$w_v$'s, so it is constant within each frequency class. Choose a
class $U$ of maximum \emph{total} weight and write $w_*$ for its
common row weight. Then $U$ is totally uniform and the bound on
the number of classes gives
\begin{equation}\label{eq:heaviest}
 w_*|U|\ge N^t/(t+1)^{|U_{\mathrm{match}}|} .
\end{equation}

To compare the containing query on $I_U$ and on $I^{\otimes t}$,
consider a match on $I_U$. The same assignment is a match on the
power, since every $\mathsf T_i$-fact of $I_U$ is the projection of a row
of $U$ and that row has positive weight on the power. Each of the
$m$ copies of $F$ in the star selects a row
of $U$ and contributes exactly $w_*$ on the power. Even if two copies
select the very same row, their atom occurrences contribute separately.
Each independent atom matches a fact of positive integer multiplicity.
Since distinct assignments remain distinct, we obtain
\begin{equation}\label{eq:star-weight}
 w_*^m p(I_U)\le p(I^{\otimes t})=p(I)^t .
\end{equation}
For the fixed instance $I$, the loss in~\eqref{eq:heaviest} is
polynomial in $t$. Since $q(I)>p(I)$, for all sufficiently large $t$
we obtain $q(I_U)>p(I_U)$ by cancelling $w_*^m>0$ in
\[
 w_*^m q(I_U)=(w_*|U|)^m
 \ge \frac{q(I)^t}{(t+1)^{m|U_{\mathrm{match}}|}}>p(I)^t\ge w_*^m p(I_U). \qedhere
\]
\end{proof}

Keeping every atom of $F$ on each arm ensures that the multiplicities
of the projection facts contribute to $w_*$ on both sides. The choice
of $t$ depends on the counterexample and plays no part in constructing
the queries.

\begin{corollary}\label{cor:arithmetic}
Both $q\sqbs p$ and $q\sqbb p$ are equivalent to the validity,
on every non-empty finite totally uniform relation $U$, of
\begin{equation}\label{eq:monomials}
 \prod_i [A_i]_U\ \ge\ \prod_j [B_j]_U.
\end{equation}
\end{corollary}
\begin{proof}
Every $I_U$ is a set instance, and comparison on it is precisely
\eqref{eq:monomials} by~\eqref{eq:count}. Conversely, Lemma~\ref{lem:canon}
turns any failure on a bag into a failure on such an instance.
\end{proof}

In Example~\ref{ex:five}, the class of $5!$ sequences using each row
exactly once has five distinct $y$-strings. The three different $xy$-tuples
occur once, twice and twice in the original relation, so there are
$5!/(2!2!)=30$ distinct $xy$-strings, and similarly for $yz$.
On this class~\eqref{eq:monomials} reads $30\cdot30\ge5\cdot120$.

Changing the first join from $y$ to $x$ gives a containing query
$p_x$ for which containment fails. On the original five rows the
$x$-degrees are three and two, giving $p_x(I_U)=9(3^2+2^2)=117<125=q(I_U)$.
The failure persists on the same $120$ orderings. There are
$\binom{5}{2}=10$ ways to place the two ones in an $x$-string,
so $30\cdot30<10\cdot120$.

\section{Comparing Two Monomials in Projection Sizes}\label{sec:projections}

To see why $[xy][yz]\ge[y][xyz]$ holds on every totally uniform
relation on $xyz$, fix a value in the column $y$ shared by $xy$
and $yz$. The $[xyz]/[y]$ rows with this value fall into
groups of $[xyz]/[xy]$ rows, one group per $xy$-tuple. Thus there
are $[xy]/[y]$ choices for $x$ and, similarly, $[yz]/[y]$ for $z$.
Each row with the given $y$ yields a distinct pair $(x,z)$, so
\[
 \frac{[xyz]}{[y]}\le\frac{[xy]}{[y]}\frac{[yz]}{[y]}.
\]
By Corollary~\ref{cor:arithmetic} this proves containment
for the pair in Example~\ref{ex:five}.

Given two lists of non-empty subsets of $V$, we call the comparison
in~\eqref{eq:monomials} a \emph{monomial--monomial inequality} (MMI).
A relation $U$ induces a valuation assigning $[A]_U$ to each $A$ in the lists.
We first ask whether the inequality holds for every non-empty finite
relation $U$, then ask the same question for totally uniform relations.
The lists, including repetitions, are given explicitly.

\subsection{Which valuations must we test?}

If we could assign the projection sizes independently, it would
suffice to compare the exponent of each parameter $[S]$ on the two
sides. Projection sizes already satisfy $[A]\le [B]$ whenever
$A\subseteq B$. More generally, several projections together can
cover the columns of a given $B_j$. We can split the exponent of
each left factor $[A_i]$ among these covers, assigning a fraction
$\lambda_{ij}$ to $B_j$.

\begin{proposition}\label{prop:arbitrary}
An MMI holds on all non-empty finite relations if and only if
there are non-negative numbers $\lambda_{ij}$ satisfying
\[
 \sum_j\lambda_{ij}\le1\quad\text{for every }i,\qquad
 \sum_{i:\,v\in A_i}\lambda_{ij}\ge1
       \quad\text{for every }j\text{ and }v\in B_j .
\]
Consequently validity on arbitrary relations is decidable in polynomial time.
\end{proposition}

For each $j$, the second condition gives a fractional edge cover
of $B_j$ by the sets $A_i\cap B_j$. Since $\pi_{B_j}U$ lies in the
join of the projections $\pi_{A_i\cap B_j}U$, the bound of Atserias,
Grohe and Marx~\cite{AGM13} gives $[B_j]\le\prod_i[A_i]^{\lambda_{ij}}$.
Multiplying over $j$ yields the MMI by the first condition, since
$[A_i]\ge1$. Conversely, a certificate of infeasibility gives one Cartesian
product per right factor. Their union violates the MMI
(Appendix~\ref{app:arbitrary}). This is a finite-set counterpart of
the argument for projected volumes in~\cite{LRR21}.

Such a union need not be totally uniform. The five rows in
Example~\ref{ex:five} form the union of $\{0\}\times\{0,1\}\times\{0\}$
and $\{0,1\}\times\{1\}\times\{0,1\}$. The products share the row
$010$, leaving one row with $y=0$ and four with $y=1$.

\subsection{Counting tuples with fixed entries}\label{sec:counts}

In the $120$-row relation of Section~\ref{sec:powers}, the bound on
$[xyz]/[y]$ allows $6\cdot6$ pairs of $x$- and $z$-strings for each
$y$-string, since $[xy]/[y]=[yz]/[y]=30/5=6$. Once we fix the
$x$-string as well, we can order the two original rows with $xy=01$
independently of the two with $xy=11$, leaving just $2!\,2!=4$
choices for $z$.

In general, write $AB$ for $A\cup B$. In a totally uniform relation
$U$ the $|U|/[B]$ rows extending any $b\in\pi_B U$ fall into groups
of $|U|/[AB]$ rows according to their entries on $A$. Thus
$\degc_U(A\mid B{=}b)$ is independent of $b$ and we write
\[
 \degc_U(A\mid B)=\frac{[AB]_U}{[B]_U},\qquad
 \degc_U(V\mid B)=\frac{|U|}{[B]_U}.
\]
In our example, the first two rules below read
$\degc(z\mid xy)=4\le6=\degc(z\mid y)$ and
$\degc(xz\mid y)=\degc(x\mid y)\degc(z\mid xy)=6\cdot4=24$.

\begin{lemma}\label{lem:counts}
For any column sets $A,B,S$ of a non-empty finite totally uniform
relation,
\begin{align}
 1\le\degc(A\mid BS)&\le\degc(A\mid S),\label{eq:rules}\\
 \degc(AB\mid S)&=\degc(A\mid S)\degc(B\mid AS),\label{eq:chain}\\
 \degc(A\mid S)&=
 \frac{\degc(B\mid S)\degc(A\mid BS)}{\degc(B\mid AS)} .\label{eq:fibre}
\end{align}
For any $a>0$,
\[
\begin{aligned}
 \degc(B\mid S)\le a &\quad\Longrightarrow\quad
     \degc(A\mid BS)\ge\degc(A\mid S)/a,\\
 \degc(A\mid BS)\le a &\quad\Longrightarrow\quad
     \degc(B\mid S)\ge\degc(A\mid S)/a .
\end{aligned}
\]
\end{lemma}
\begin{proof}
At a fixed $S$-tuple, prescribing a compatible $B$-tuple restricts
the choices on $A$ to a non-empty subset. Each choice on $A$ at
the given $S$-tuple admits exactly $\degc(B\mid AS)$ extensions on
$B$, giving~\eqref{eq:chain}. Counting in the opposite order
gives~\eqref{eq:fibre}. The two lower bounds follow since
$\degc(B\mid AS)\ge1$.
\end{proof}

\subsection{Nested and crossing projections}

Crossing explains why the local counts in the Introduction can miss
a shared fact. Does crossing alone account for undecidability?
We can vary the projections $A_i$ of the containee while leaving
all join sets $B_j$ unrestricted. Since every variable of $F$ occurs
in $\mathsf R$, two variables cross precisely when each occurs in some $\mathsf T_i$
without the other. Thus $q$ is hierarchical exactly when the $A_i$
form an inclusion chain. In that case containment amounts to assigning
each $B_j$ a distinct position $i$ with $B_j\subseteq A_i$
(Proposition~\ref{prop:chain}).

Two chains already allow arbitrarily many pairs of variables to
cross. A two-row test is known when each $B_j$ is a singleton or
all of $V$~\cite[Section~4.4]{Hannula24}. Here the restriction
is on the $A_i$ alone.

\begin{proposition}\label{prop:grid}
When two inclusion chains cover the sets $A_i$, containment for
the pairs~\eqref{eq:pair} is decidable in polynomial time under both
bag semantics. Whenever containment fails, a canonical instance with
two full rows witnesses the failure.
\end{proposition}

On two rows a projection has size two if it distinguishes the rows
and one otherwise. Along each chain the projections on which the
rows agree form a prefix. For each pair of prefixes, possibly
empty, we take two rows agreeing exactly on the union of the selected
sets, omitting the case where it is $V$. Appendix~\ref{app:twochains}
combines the projection sizes of these relations with weights that
preserve the left factors and never decrease the right ones.
Thus if the inequality fails, it fails on one of these relations.

With both lists unrestricted, we shall encode a computation in
the lists so that a counterexample exists exactly when the machine
halts. Our witnesses are \emph{finite linear relations}, obtained by
applying a list of linear maps to every vector of a common
finite-dimensional space over a finite field. They are binary
linear when the field is $\mathbb F_2$.

\begin{theorem}\label{thm:mmi}
Validity of MMIs on non-empty finite totally uniform relations is
\cce-complete. From an input $x$ to a fixed universal Turing machine
$\mathcal M$ we can compute a finite set of columns $G$ and two
lists of non-empty subsets of $G$ such that
\begin{enumerate}
\item if $\mathcal M$ runs forever on $x$, then~\eqref{eq:monomials}
holds for every non-empty finite totally uniform relation on $G$,
\item if $\mathcal M$ halts on $x$, then on some binary linear relation
on $G$ the right product is at least twice the left product.
\end{enumerate}
\end{theorem}

In particular, no computable function of the two lists can bound the
number of rows needed to witness failure in general. With such a bound,
one could enumerate the relations up to renaming values in each column,
check total uniformity, and compare the two integer products.

\section{Encoding a Computation by Matrix Equations}\label{sec:machine}

To prove Theorem~\ref{thm:mmi} we reduce the \cce-complete
non-halting problem~\cite{Tur37,Soare16} to validity on totally
uniform relations. In extensions of CQs, reductions from Hilbert's
tenth problem~\cite{Mat93} can use sums of monomials~\cite{IR95,JKV06,MO25}.
Here each side is a single monomial. We encode a computation
through the dependencies among the projections of one relation.
We shall read the rank of a matrix by counting the distinct
values of one column when we fix another.

Every finite linear relation $U$ is totally uniform. Indeed, given
two tuples in a projection with full extensions $u,u'\in U$,
translation by $u'-u$ gives a bijection between their sets of
extensions. A projection
is itself the image of a linear map, so over the two-element field
$\mathbb F_2$ its size is two raised to the rank of that map.

We adapt Li's use of differences to represent endomorphisms and
of the identity map to change indices~\cite{Li23}. Let the columns $X_1,\ldots,X_4$ range freely over
$\mathbb F_2^N$ and append columns $A_{ij}=X_j-AX_i$ for square
matrices $A$ of order $N$ and distinct $i,j$. We call the entry in
$A_{ij}$ the label on the edge from source $X_i$ to target $X_j$. Each choice of $X_j$
leaves $X_i$ free, so the possible values of $A_{ij}$ form a translate
of the image of $A$. In this relation
\begin{equation}\label{eq:matrix-rank}
 \degc(A_{ij}\mid X_j)=2^{\operatorname{rank} A}.
\end{equation}
A non-zero matrix therefore gives at least two distinct label values
at each fixed target. With the same base columns for all matrices,
we can compare their ranks on one relation.

We associate a matrix $D_{C_j}$ with the configuration $C_j$ reached
after $j$ steps. We require the rank to grow by a factor of at
least two at each step. By~\eqref{eq:matrix-rank} the new degree is then
at least the square of the previous one.
These successive squarings will absorb the factors lost on relations
where the equations fail to hold exactly (Section~\ref{sec:growth}).

To see how a transition can double the rank, consider a run of
length $H$ and a basis indexed by strings
$\beta\in\{1,2\}^{\le H}$. In this example $D_{C_j}$ fixes the $2^j$
basis vectors indexed by strings of length $j$ and sends the rest
to zero. The strings of length $j+1$ form two disjoint copies of
those of length $j$, one for each possible first symbol.
The map $R_c$ prepends $c$ to a string and $L_b$ removes a leading $b$,
with either operation giving zero when it is undefined.

Writing $D=D_{C_j}$ and $M=D_{C_{j+1}}$ and reading products from right
to left, we recover $D$ from both $L_1MR_1$ and $L_2MR_2$, whereas $L_2MR_1$
vanishes because $L_2$ rejects the symbol written by $R_1$.
The three identities needed at each step are therefore
\begin{equation}\label{eq:matrix}
 \begin{pmatrix}L_1\\L_2\end{pmatrix} M
 \begin{pmatrix}R_1&R_2\end{pmatrix}
 =\begin{pmatrix} D & *\\ 0 & D\end{pmatrix},
\end{equation}
where all six matrices are square of the same order and the upper right
block is unrestricted. The diagonal equations alone allow all six
matrices to be the identity. The zero in the lower left block forces
$\operatorname{rank}M\ge 2\operatorname{rank}D$. Indeed, the image on
the right contains $\operatorname{im}D\times\{0\}$, and its projection
on the second coordinate is $\operatorname{im}D$, while the map on
the left factors through $M$.

Although the run can be arbitrarily long, the machine has only finitely
many rules. We shall derive~\eqref{eq:matrix} at every step from three
equations per rule and a fixed set of commutations. To this end we
represent each configuration by a word whose letters denote square
matrices of the same order over $\mathbb F_2$ and whose value is their
product.

The deterministic machine $\mathcal M$ has a two-way infinite tape and
halts exactly when no transition is defined for the current state and
scanned symbol. Its binary input $x$ encodes a machine and a word with
delimiters, so that $\mathcal M$ can simulate the former on the latter.
It loops on malformed codes. Pairing a recogniser that halts precisely
on the members of a c.e.\ set with its input gives the required reduction
from the complement of that set.

A configuration $C=(\gamma,w_L,w_R,w_J)$ consists of a state $\gamma$
and three stacks, written top first. The first two start immediately
to the left of the head and at the head, respectively. A bottom marker
$\bot$, distinct from every tape symbol including the blank, represents
the blank continuation on either side. The third stack records the
history of the run. Initially $C_0=(\gamma_0,\bot,x\bot,\epsilon)$,
where $\epsilon$ is the empty string, so the total stack length is
$m_x=|x|+2$.

A rule matches the prefix $B$ consisting of the state, both tape tops
and the empty history prefix. It updates the state and the tape prefixes
and pushes onto the history a symbol identifying the rule, including
both tape tops (Appendix~\ref{app:machine}). If $B'$ is the updated
prefix and $\mathbf r$ the triple of untouched suffixes, the transition
is $B\mathbf r\mapsto B'\mathbf r$, with concatenation on each stack
separately.

The history records the time by its length and allows us to recover
the predecessor. Indeed, for every rule $B\mapsto B'$, every suffix
triple $\mathbf r$ and every step $C_j\mapsto C_{j+1}$ of the run on $x$,
\begin{equation}\label{eq:guard}
 B\mathbf r=C_j\quad\Longleftrightarrow\quad B'\mathbf r=C_{j+1}.
\end{equation}
Determinism gives the forward implication. Conversely, if
$B'\mathbf r=C_{j+1}$, the history top identifies $B\mapsto B'$ as
the rule used, so $C_j=B\widetilde{\mathbf r}$ for some suffix triple.
Cancelling the three stack prefixes in
$B'\widetilde{\mathbf r}=B'\mathbf r$ gives $\widetilde{\mathbf r}=\mathbf r$.
No updated prefix matches $C_0$, whose history is empty, and no rule
applies to a halting configuration.

Each stack symbol $z$, tagged by its stack, and each state have a push
letter $P_z$ and a pop letter $Q_z$. Since products act from right
to left, pushing a string $w=z_1\cdots z_k$ with $z_1$ on top and
popping it again correspond to $P_w=P_{z_1}\cdots P_{z_k}$ and
$Q_w=Q_{z_k}\cdots Q_{z_1}$, respectively.
For a configuration or prefix $C$ the push word $U_C$, the pop
word $V_C$ and their product $D_C$ are
\[
 U_C=P_\gamma P_{w_L}P_{w_R}P_{w_J},\qquad
 V_C=Q_{w_J}Q_{w_R}Q_{w_L}Q_\gamma,\qquad D_C=V_CU_C .
\]
Empty strings contribute no letters, and for a suffix triple we omit
the state letters. In the finite model of Lemma~\ref{lem:finite},
$D_B$ will test whether completing $\mathbf r$ with $B$ gives the
configuration reached at a specified time.

The three stack prefixes may be separated in the word by letters
belonging to the suffixes. To bring them together and apply a rule
independently of the suffixes, we impose the commutations
\[
 P_zP_{z'}=P_{z'}P_z,\quad Q_zQ_{z'}=Q_{z'}Q_z,\qquad
 R_cP_z=P_zR_c,\quad L_bQ_z=Q_zL_b .
\]
The first two apply to symbols $z,z'$ of distinct stacks, the last two
to each stack symbol $z$ and the four additional letters $L_b,R_c$,
$b,c\in\{1,2\}$. State letters take part in none of these commutations.
For each rule $B\mapsto B'$ we impose
\begin{equation}\label{eq:branchrules}
 L_1D_{B'}R_1=D_B,\qquad L_2D_{B'}R_2=D_B,\qquad L_2D_{B'}R_1=0 .
\end{equation}
The alphabet and equations are fixed. Only the distinguished word
$D_{C_0}$ depends on $x$. For the estimates in Section~\ref{sec:growth}
we count each replacement, including commutations. A replacement by
zero absorbs the surrounding word in the same step.

\begin{lemma}\label{lem:step}
For every step $C_j\mapsto C_{j+1}$, the words $L_bD_{C_{j+1}}R_c$
rewrite to $D_{C_j}$ for $b=c$ and to zero for $(b,c)=(2,1)$.
Each rewrite uses at most $n_j^2$ replacements on words of length at most
$n_j=4+2(m_x+5(j+1))$.
\end{lemma}

\begin{proof}
For $C_j=B\mathbf r$ and $C_{j+1}=B'\mathbf r$, commuting letters of
different stacks gives $U_{B'\mathbf r}=U_{B'}U_{\mathbf r}$ and
$V_{B'\mathbf r}=V_{\mathbf r}V_{B'}$, and likewise for $B$. Commuting
the suffix letters past $L_b,R_c$ then gives
\[
 L_b D_{B'\mathbf r} R_c
 = V_{\mathbf r} (L_b D_{B'} R_c) U_{\mathbf r} .
\]
For $b=c$,~\eqref{eq:branchrules} gives $V_{\mathbf r}D_BU_{\mathbf r}$,
which shuffles back to $D_{C_j}$, whereas for $(b,c)=(2,1)$ the whole
word becomes zero.

Each step adds at most two symbols per tape stack and one to the history.
With two letters per stack symbol and at most four others, all words
have length at most $n_j$. Moving the suffixes out and back takes at
most two shuffles, each crossing every inverted pair at most once.
Including the rule gives at most $2\binom{n_j}{2}+1\le n_j^2$ replacements.
\end{proof}

\begin{lemma}[A finite model]\label{lem:finite}
The machine $\mathcal M$ halts on $x$ if and only if the equations
admit a simultaneous solution by endomorphisms of a finite-dimensional
vector space over $\mathbb F_2$ with $D_{C_0}\ne 0$.
\end{lemma}

\begin{proof}
In any solution, Lemma~\ref{lem:step} gives~\eqref{eq:matrix} at
every step, whence $\operatorname{rank}D_{C_j}\ge
2^j\operatorname{rank}D_{C_0}$. If $D_{C_0}\ne 0$, an infinite run
would therefore force the rank to exceed the dimension of the space.

Conversely, suppose the run ends at $C_H$. We record the run in the
basis itself, with $2^j$ copies of the configuration $C_j$, one for
each string $\beta\in\{1,2\}^j$. To allow the stacks to be built up
one symbol at a time, we also need all triples of suffixes of the
stacks of each $C_j$, with the three lengths chosen independently.
Their union $\mathcal D$ is finite, contains the triple $\mathbf o$ of empty
strings and is closed under taking further suffixes. The basis is
the disjoint union of the sets of stateless and stateful vectors,
respectively given by
\[
\begin{aligned}
 &\{(\mathbf r,\beta):\mathbf r\in\mathcal D,\ \beta\in\{1,2\}^{\le H}\},\\
 &\{(C_j,\beta):0\le j\le H,\ \beta\in\{1,2\}^{j}\}.
\end{aligned}
\]
Each letter acts by a partial map of the basis, extended by zero on
undefined inputs and then by linearity over any field, a fact we use
in Corollary~\ref{cor:rank}. A stack push acts on a stateless vector by prepending its symbol to
the appropriate stack if the resulting triple belongs to $\mathcal D$.
The state push $P_\gamma$ tests whether the stacks and state
agree with the run at time $|\beta|$. It takes
$(\mathbf r,\beta)$ to $(C_j,\beta)$ precisely when $j=|\beta|$ and
$C_j$ has state $\gamma$ and stacks $\mathbf r$. Both kinds of push
retain $\beta$, and each pop is the partial inverse of its push.
On stateless vectors $R_c$ prepends $c$ to $\beta$ when $|\beta|<H$,
and $L_c$ is its partial inverse.

Pushes on different stacks commute since the presence of the final
triple guarantees that of both intermediate triples by suffix closure,
whereas its absence makes both orders give zero. By the same closure, pops on different
stacks succeed in both orders exactly when the two top symbols match.
The commutations involving $R_c,L_b$ hold because the stateless basis
is a Cartesian product and the operations act on different factors.
On stateful inputs both sides of every commutation vanish.

For any prefix $B$, including a full configuration, $U_B$ sends
$(\mathbf r,\beta)$ to $(C_j,\beta)$ precisely when $B\mathbf r=C_j$
and $|\beta|=j$. Indeed, the state push requires both conditions, and
whenever they hold, suffix closure guarantees all intermediate stack
triples. Since $V_B$ reverses the successful pushes, $D_B$ fixes
exactly these stateless basis vectors and sends all others to zero.

For a rule $B\mapsto B'$ and $j=|\beta|<H$,~\eqref{eq:guard} now
shows that $D_B$ fixes $(\mathbf r,\beta)$ exactly when $D_{B'}$
fixes $(\mathbf r,c\beta)$, for either $c$. If neither prefix matches, both sides vanish, as
happens for every unused rule. When they match, for example,
\[
 (\mathbf r,\beta)\xrightarrow{R_1}(\mathbf r,1\beta)
 \xrightarrow{D_{B'}}(\mathbf r,1\beta)\xrightarrow{L_1}(\mathbf r,\beta).
\]
Thus $L_bD_{B'}R_c$ agrees with $D_B$ for $b=c$ and vanishes for
$b\ne c$, since $L_b$ can remove only a leading $b$. At $|\beta|=H$
both $R_c$ and $D_B$ vanish, the latter because $C_H$ has no successor.
On stateful inputs the first operation on each side already gives zero,
so~\eqref{eq:branchrules} holds on the whole basis. Finally, $D_{C_j}$
fixes all $2^j$ vectors $(\mathbf o,\beta)$ with $|\beta|=j$. In particular,
$D_{C_0}$ fixes $(\mathbf o,\epsilon)$ even when $H=0$.
\end{proof}

\section{Matrix Products and Projection Sizes}\label{sec:products}

In the relation built from a matrix solution, the labels on
two consecutive edges determine the label of the product. Two rows of an
arbitrary totally uniform relation may agree on both input labels
and disagree on the output. Containment must cover such relations
as well.

We therefore count the possible outputs for each pair of inputs
and the choices on one side of an equation given the other.
These counts enter a product $\Omega_U$ of ratios of projection
sizes. Our MMI asks whether a power of $\Omega_U$ bounds the initial
label count at a fixed target. Extra choices increase the allowance
on the left, while on a matrix solution $\Omega_U=1$.
Clearing denominators gives the two monomials of
Theorem~\ref{thm:mmi}. Table~\ref{tab:proof} traces the bounds from one
product to the whole run.

\begin{table}[!ht]
\centering
\caption{Bounding the initial label count $\sigma_U(M^{(0)})$ by $\Omega_U^{C_x}$ for a non-halting input $x$.}
\label{tab:proof}
\small
\setlength{\tabcolsep}{0.45em}
\renewcommand{\arraystretch}{1.12}
\begin{tabular*}{\linewidth}{@{\extracolsep{\fill}}llp{.755\linewidth}@{}}
\toprule
Section & Quantity & Role in the proof \\
\midrule
\ref{sec:represent} & $\sigma_U(A)$ &
Counts labels at a fixed target. In the matrix model this gives $2^{\operatorname{rank} A}$. \\
& $\tau$ & A fraction $1/\tau$ of the possible tuples on the four base columns occur in $U$. \\
& $\Delta(A,A')$ & Replacing $A$ by $A'$ changes $\sigma$ by at most this factor in either direction. \\
& $\Omega_U$ & The product of $\tau$ and the ratios for the original families, products and equations. \\
\addlinespace
\ref{sec:representatives} & $\lambda_U$ & $\lceil\lambda_U\rceil$ labels on the first edge of the lower path can cover half the rows (Figure~\ref{fig:paths}). \\
\ref{sec:preserving} & $\theta$ & Bounds each factor of $\Omega_U$ and the four ratios~\eqref{eq:selection} for each added column. \\
\addlinespace
\ref{sec:count-pairs}--\ref{sec:branches} & $f$ & A local bound $f\ge\theta$ gives $f^K$ for the new ratios and output degrees (Lemma~\ref{lem:product}). \\
\ref{sec:rewrites} & $K=2^9$ & At height $v$ the bound is $\theta^{K^v}$. For a balanced tree with $n$ leaves, $K^v\le Kn^9$. \\
& $\Pi(n)$ & One rewrite in context gives $\Delta\le\theta^{\Pi(n)}$ for words of length at most $n$. \\
\addlinespace
\ref{sec:squaring} & $g_x(j)$ & Branching and rewriting give $\sigma_j^2\le\sigma_{j+1}\theta^{g_x(j)}$ for successive label counts. \\
& $C_x$ & Step $j$ contributes $g_x(j)/2^{j+1}$ to the initial exponent. A single $C_x$ computed from $x$ covers every finite prefix. \\
\bottomrule
\end{tabular*}
\Description{The first rows identify the projection counts in the inequality.
The remaining rows follow the bounds from one added product to a machine
step and then to every finite prefix of the run.}
\end{table}

\subsection{Representing the equations}\label{sec:represent}

To compute $LR$ we follow the edge for $R$ first. With the
matrix labels $A_{ij}=X_j-AX_i$ of Section~\ref{sec:machine}
the intermediate vector cancels, since
\[
 L_{jk}+L(R_{ij})=(X_k-LX_j)+L(X_j-RX_i)=X_k-LR X_i .
\]
Thus the labels on any such path determine the same output.
For the identity matrix the label is $E_{ij}=X_j-X_i$.
Changing the target of $A_{ij}$ to $k$, or the source of $A_{jk}$ to $i$, gives
$A_{ik}=A_{ij}+E_{jk}=A(E_{ij})+A_{jk}$.

In a non-empty finite totally uniform relation $U$ with four base columns
$X_1,\ldots,X_4$, a \emph{family} $A$ consists of a column $A_{ij}$
for every ordered pair of distinct indices. Throughout the construction
the vertices of each path are distinct. The entries of $A_{ij}$
are the labels on that edge. Column values may coincide, and
the same family may be used more than once. We reserve a family
$E$ to represent the identity matrix and set $O_{ij}=X_j$ for
the zero family. We count the labels at a fixed target by
$\sigma_U(A)=\degc_U(A_{12}\mid X_2)$, omitting the subscript when
$U$ is fixed. For example, on two-bit vectors the zero map, the
projection $(u,v)\mapsto(0,v)$ and the identity each give four
distinct labels in total. Fixing $X_2$ leaves respectively one,
two and four choices, in agreement with~\eqref{eq:matrix-rank}.

Write $r_i=[X_i]$ and $\tau=\prod_{i=1}^4 r_i/[X_1\cdots X_4]$.
Thus $\tau$ compares the number of possible combinations of base
values with the number that actually occur. For disjoint sets $S,S'$ of base indices
write $X_S=\{X_i:i\in S\}$. If $\tau\le f$, then
\begin{equation}\label{eq:base}
       \degc(X_S\mid X_{S'})\ge \frac{\prod_{i\in S}r_i}{f},
\end{equation}
since the full projection has size at most $[X_S X_{S'}]$ times the
product of the omitted base sizes, and $[X_{S'}]\le\prod_{i\in S'}r_i$.

For distinct $i,j,k$ we use five ratios. The first three, the
\emph{edge ratios}, concern the edge $i\to j$. For the last two we
fix the labels along $i\to j\to k$ and count those on $i\to k$.
\begin{subequations}\label{eq:tests}
\begin{align}
 \degc(A_{ij}\mid X_iX_j)
   &\qquad\text{labels at fixed endpoints}\label{eq:label}\\
 \degc(X_j\mid X_iA_{ij})
   &\qquad\text{target values at fixed source and label}\label{eq:target}\\
 \frac{[X_i][A_{ij}]}{[X_i A_{ij}]}
   &\qquad\text{total labels divided by labels at one source value}\label{eq:range}\\
 \degc(A_{ik}\mid A_{ij}E_{jk})
   &\qquad\text{changing the target of $A_{ij}$ to $k$}\label{eq:move-target}\\
 \degc(A_{ik}\mid E_{ij}A_{jk})
   &\qquad\text{changing the source of $A_{jk}$ to $i$}\label{eq:move-source}
\end{align}
\end{subequations}
In the matrix model all three edge ratios are one, since the
endpoints determine the label, the source and label determine the
target, and every label occurs at every source. For $E$ we also use
the \emph{reversal degrees} $\degc(E_{ij}\mid E_{ji})$ for all
$i\ne j$, since $E_{ji}=-E_{ij}$ in this model.

If $f\ge1$ bounds $\tau$ and the five ratios of $E$, then it also
bounds the five ratios of $O$. Indeed,
\eqref{eq:range} for $O$ is at most $\tau$ by~\eqref{eq:base},
and changing the target leaves at most
$\degc(X_k\mid X_j E_{jk})\le f$ choices.

More generally, if $f$ bounds $\tau$ and the three edge ratios
\eqref{eq:label}--\eqref{eq:range} of $A$ on $(i,j)$, then
\begin{equation}\label{eq:edge-size}
                  r_j/f^2\le [A_{ij}]\le r_j f^2.
\end{equation}
Indeed, at a fixed source there are at least $r_j/f$ targets by
\eqref{eq:base} and at most $f$ per label by~\eqref{eq:target},
hence at least $r_j/f^2$ labels. There are at most $r_j f$ labels
at that source by~\eqref{eq:label}, and~\eqref{eq:range} bounds
the total number of labels by $f$ times this many.

An \emph{evaluation} assigns families to the nodes of a binary
bracketing of a word, starting with its letters at the leaves.
At a node multiplying $L$ and $R$ with output $Z$, the
\emph{output degree} on the path $i\to j\to k$ is
$\degc(Z_{ik}\mid R_{ij}L_{jk})$. It counts the possible output
labels for a fixed pair of input labels. We take output degrees
over all paths with distinct $i,j,k$ and write $LR$ for the
chosen output.
Different evaluations may give different columns, which we compare
by the factor
\[
 \Delta(A,A')=\max_{i\ne j}\max\{\degc(A_{ij}\mid A'_{ij}),
                                \degc(A'_{ij}\mid A_{ij})\}.
\]
We call the two degrees at a given $(i,j)$ the \emph{directional
degrees}. At factor one each label determines its counterpart. Adjoining
an intermediate label and using~\eqref{eq:chain} gives
\begin{equation}\label{eq:rho}
 \Delta(A,A'')\le\Delta(A,A')\Delta(A',A''),\qquad
 \sigma(A)\le\Delta(A,A')\sigma(A').
\end{equation}

\begin{definition}\label{def:cost}
Fix evaluations of all non-zero equation sides and of $D_{C_0}$,
splitting the latter word recursively into halves, the shorter half
first. The original columns $G$ comprise the four base columns
and the columns of $E$, of one family per letter and of one
family per internal node of these trees. All occurrences of a
letter use the same family. Write $M^{(0)}$ for the output of $D_{C_0}$.

On a totally uniform relation $U$, let $\Omega_U$ be the product
of $\tau$ and the following factors. For each ordered pair of distinct
indices take the three edge ratios of each listed family, the reversal
degree of $E$ and both directional degrees between the outputs of
each equation, interpreting a zero side by $O$. For each ordered
triple of distinct indices take~\eqref{eq:move-target}
and~\eqref{eq:move-source} for each listed family and the output
degree at each internal node.
\end{definition}

To see that $\Omega_U=1$ on a matrix solution, fix a source
$X_i$. The target $X_j$ ranges freely, hence so does its translate
by $-AX_i$. Reversal is negation and the identities above give
all changes of endpoint and all products. On a halt, Lemma~\ref{lem:finite}
and~\eqref{eq:matrix-rank} give $\sigma(M^{(0)})\ge2$. On a non-halting
input $x$ we seek a computable positive integer $C_x$ such that
\begin{equation}\label{eq:cost-mmi}
                       \Omega_U^{C_x}\ge\sigma_U(M^{(0)})
\end{equation}
on every non-empty finite totally uniform relation $U$ on $G$.
The input $x$ fixes $G$ and, by Section~\ref{sec:squaring}, the
exponent $C_x$, hence both lists of the MMI.

If, for example, a pair of input labels at one of the original
product nodes allows two outputs, then $\Omega_U\ge2$, so a counterexample
needs more than $2^{C_x}$ initial labels at a fixed target.
In general, if~\eqref{eq:cost-mmi} fails on $U$, the quotient
$\sigma_U(M^{(0)})/\Omega_U^{C_x}$ exceeds one. After some finite
number $J$ of squarings it exceeds $|U|$. It would therefore suffice
to show that the label count at step $J$ is at least this
$2^J$-th power, since a column has at most $|U|$ distinct entries.

Following those $J$ steps may require products with no columns
in $G$. Once we know this prefix we can list the missing products
and supply their columns by selecting rows from direct powers of
the relation. The extra columns enter only the proof. Since selection
and direct powers change the number of rows, we must preserve the
strict comparison with the \emph{new} row count for the same $J$.

\subsection{Finding the product in another row}\label{sec:representatives}

Fix distinct endpoints $i,k$ and let $j<\ell$ be the two remaining
indices. In Figure~\ref{fig:paths} the upper path through $X_j$ has
labels $P=(R_{ij},L_{jk})$. In the matrix model the lower path
through $X_\ell$ has labels
\[
 R_{i\ell}=X_\ell-RX_i,\qquad L_{\ell k}=X_k-LX_\ell .
\]
The upper path uses only $X_i,X_j,X_k$, so fixing its labels and
the endpoints leaves $X_\ell$ free.
We can therefore take $X_\ell=RX_i$, so that $R_{i\ell}=0$ and
$L_{\ell k}=X_k-LRX_i$. Fixing the first label
to any other value $a$ translates every answer by the same vector
$-La$, preserving all counts.

\begin{figure}[ht]
\centering
\begin{tikzpicture}[x=1cm,y=1cm,font=\small,
  vertex/.style={draw=black!70,circle,minimum size=7mm,fill=white,inner sep=1pt},
  edge/.style={-{Stealth[length=1.8mm]},line width=.55pt},
  lab/.style={inner sep=1.5pt,fill=white}]
\node[vertex] (i) at (0,0) {$X_i$};
\node[vertex] (j) at (2.5,.98) {$X_j$};
\node[vertex,fill=blue!5] (l) at (2.5,-.98) {$X_\ell$};
\node[vertex] (k) at (5,0) {$X_k$};
\draw[edge] (i) -- node[lab,above=2pt] {$R_{ij}$} (j);
\draw[edge] (j) -- node[lab,above=2pt] {$L_{jk}$} (k);
\draw[edge] (i) -- node[lab,below=2pt] {$R_{i\ell}$} (l);
\draw[edge] (l) -- node[lab,below=2pt] {$L_{\ell k}$} (k);
\draw[edge,dashed,black!55] (j) -- node[lab] {$E_{j\ell}$} (l);
\node[anchor=west] at (5.58,0) {$
\setlength{\arraycolsep}{3pt}\begin{array}{@{}l@{\enspace}ccccc@{}}
 & X_iX_k & P & R_{i\ell} & L_{\ell k} & Z_{ik}\\
\midrule
\text{Representative} & \mathbf b & \mathbf p & a_* & d_* & d_*\\
\text{Another row} & \mathbf b & \mathbf p & a & d & d_*\\
\end{array}$};
\end{tikzpicture}
\caption{The rows agree on the endpoints $X_i,X_k$ and upper labels $P$.
A representative with a selected first label $a_*$ on the lower
path supplies its second label $d_*$ to the whole group in column $Z_{ik}$.
Lemma~\ref{lem:product} uses the dashed edge $E_{j\ell}$ and its
reverse to change the intermediate vertex from $j$ to $\ell$.}
\Description{Two paths connect i to k via j and l. The dashed edge joins
the two intermediate vertices. Both rows in the table receive the
representative's second lower label as their new product label.}
\label{fig:paths}
\end{figure}

Here the upper path and the endpoints each determine the product
label, which in turn determines the target given the source.
Its range is the same as that of $L_{\ell k}$. The idea of finding
a common value for the two descriptions of the output was inspired
by the work of Ahlswede and K\"orner~\cite{AK06}.

In a general relation we group rows by $T=P X_i X_k$ and
copy the entry of $L_{\ell k}$ from a representative of each
retained group into a new column $Z_{ik}$. Matching on $P$
lets us count the possible outputs at fixed upper labels.
Matching also on $X_i,X_k$ ensures that the representative
has the same source and target.

A single value of $R_{i\ell}$ may no longer occur in every group.
In a totally uniform relation $U$ there are $[R_{i\ell}]$ possible
first labels and $\degc(R_{i\ell}\mid T)$ in each group. Writing
\[
 \lambda_U=\frac{[R_{i\ell}]}{\degc(R_{i\ell}\mid T)}
           =\frac{[T][R_{i\ell}]}{[T R_{i\ell}]},
\]
we see that each first label occurs in a fraction $1/\lambda_U$
of the groups. When $\lambda_U=1$ any one label works. In general
we can cover half the rows with $\lceil\lambda_U\rceil$ labels.

Since selection can destroy total uniformity, we bound the maximum
degree in the resulting relation $\widetilde U$, written
$\degc_{\max,\widetilde U}(A\mid B)=
\max_{b\in\pi_B\widetilde U}\degc_{\widetilde U}(A\mid B{=}b)$.

\begin{lemma}[Selecting representatives]\label{lem:select}
Let $U$ be a non-empty finite totally uniform relation with paths
as above and let $\lambda=\lambda_U$. We can retain at least half
its rows and append a column $Z_{ik}$ determined by $T$ so that the
resulting relation $\widetilde U$ satisfies
\begin{align*}
 [Z_{ik}]_{\widetilde U} &\le [L_{\ell k}]_U,\\
 \degc_{\max,\widetilde U}(Z_{ik}\mid P)
 &\le2\lambda\,\degc_U(L_{\ell k}\mid P R_{i\ell}),\\
 \degc_{\max,\widetilde U}(Z_{ik}\mid X_iX_k)
 &\le2\lambda\,\degc_U(L_{\ell k}\mid X_iX_k R_{i\ell}),\\
 \degc_{\max,\widetilde U}(X_k\mid X_i Z_{ik})
 &\le2\lambda\,\degc_U(X_k\mid X_i R_{i\ell} L_{\ell k}).
\end{align*}
\end{lemma}
\begin{proof}
Each group contains $[R_{i\ell}]/\lambda$ distinct first labels.
Counting these incidences over the remaining groups, some label
covers at least a $1/\lambda$ fraction of them. After at most
$\lceil\lambda\rceil$ greedy choices the uncovered fraction is at most
$(1-1/\lambda)^{\lceil\lambda\rceil}
\le(1+\lceil\lambda\rceil/\lambda)^{-1}\le1/2$,
using $(1-1/\lambda)^{-1}\ge 1+1/\lambda$ and the binomial theorem
when $\lambda>1$. For $\lambda=1$ the first choice covers every group.

In each covered group we choose a representative whose first lower
label is among those selected. For each representative $v$
we form the pair $(v_T,v_{L_{\ell k}})$, with the second entry in a
fresh column $Z_{ik}$. Joining $U$ on $T$ with these pairs keeps
every row of the covered groups. Since the groups
have equal size, at least half the rows survive, and each new value
already occurs in $L_{\ell k}$.

For fixed $P$, each selected first label allows at most
$\degc_U(L_{\ell k}\mid P R_{i\ell})$ second labels on the
representatives. The same count applies with $X_iX_k$ in place of
$P$. A retained row and its representative agree on $X_i$ and $X_k$,
and the row's entry in $Z_{ik}$ is the representative's second lower
label. At fixed $X_i,Z_{ik}$, each selected first label therefore
leaves at most $\degc_U(X_k\mid X_i R_{i\ell}L_{\ell k})$ values of $X_k$.
Summing over at most $\lceil\lambda\rceil\le2\lambda$ first labels
proves the three bounds.
\end{proof}

\subsection{Preserving a strict violation}\label{sec:preserving}

Selecting representatives can cost us half the rows and leave
the remaining rows with unequal degrees. Keeping a largest frequency
class in a direct power restores uniformity, but also raises the
loss of rows to that power. We therefore amplify the strict
violation first, by taking a power while all rows are still present.

For each appended column $Z_{ik}$ we record the two paths used to
obtain it. Later selections can change the degrees of earlier
columns, so we recompute $\lambda=\lambda_U$ and the four ratios
below on the current relation.

\begin{definition}\label{def:invariant}
Let $U$ be a non-empty finite totally uniform relation on $G$ and
the columns appended so far. We call $\theta\ge1$ a \emph{common bound}
on $U$ if it bounds each factor of $\Omega_U$ and, for each
appended column $Z_{ik}$, the four ratios
\begin{equation}\label{eq:selection}
\begin{gathered}
 \frac{[Z_{ik}]}{[L_{\ell k}]},\qquad
 \frac{\degc(Z_{ik}\mid P)}{\lambda\degc(L_{\ell k}\mid P R_{i\ell})},\\
 \frac{\degc(Z_{ik}\mid X_iX_k)}
      {\lambda\degc(L_{\ell k}\mid X_iX_k R_{i\ell})},\qquad
 \frac{\degc(X_k\mid X_i Z_{ik})}
      {\lambda\degc(X_k\mid X_i R_{i\ell}L_{\ell k})}.
\end{gathered}
\end{equation}
For the exponent $C_x$ in~\eqref{eq:cost-mmi} and $J\ge1$,
the \emph{invariant} on $(U,\theta)$ requires this common bound and
\begin{equation}\label{eq:surplus}
       \left(\frac{\sigma_U(M^{(0)})}{\theta^{C_x}}\right)^{2^J}>|U|.
\end{equation}
\end{definition}

If~\eqref{eq:cost-mmi} fails on the initial relation $U_0$, we
take $\theta_0=\Omega_{U_0}$, since every factor is at least one.
The quotient $\sigma_{U_0}(M^{(0)})/\theta_0^{C_x}$ exceeds one,
so~\eqref{eq:surplus} holds for all sufficiently large $J$.
On subsequent relations $\theta$ need only bound the factors
individually and the ratios in~\eqref{eq:selection}.

\begin{lemma}\label{lem:power}
Let $\theta$ be a common bound on $U$ and suppose both input
families for a new product column are present. For every positive
integer $t$, we can obtain a totally uniform relation $W$ with
this additional column and common bound $\theta'=(4^4\theta^t)^s$ for some positive integer $s$, where
\begin{equation}\label{eq:loss}
 |W|\le |U|^{ts},\qquad
 4^{-s}([S]_U)^{ts}\le [S]_W\le ([S]_U)^{ts}
 \quad\text{for every old column set }S .
\end{equation}
\end{lemma}
\begin{proof}
Since degrees multiply in direct powers, $U^t$ is totally uniform.
Let $\widetilde U$ be the relation obtained from $U^t$ by
Lemma~\ref{lem:select}. Choose $s$ large enough that
$(s+1)^{|\widetilde U|}\le2^s$ and let $W$ be a largest frequency
class in $(\widetilde U)^s$. Any two sequences in $W$ differ by a
permutation of the $s$ positions, each holding a full row of
$\widetilde U$ including its entry in $Z_{ik}$. Hence $W$ is totally
uniform by Section~\ref{sec:powers}, and the bound on the number of
classes gives
\[
 |U|^{ts}\ge|W|\ge |\widetilde U|^s/(s+1)^{|\widetilde U|}
                  \ge (|U|^t/4)^s .
\]
Each tuple on old columns $S$ in $W$ has at most
$(|U|/[S]_U)^{ts}$ extensions, since the new label is determined
by the old row. Dividing by this number proves~\eqref{eq:loss}.

An old ratio can exceed its $ts$-th power only through a decrease
in a denominator factor. Each factor of $\Omega_U$ has a single
projection size in its denominator, as does the first ratio
in~\eqref{eq:selection}. The other three ratios have four each, counting
repetitions. For example,
\[
 \frac{\degc(Z_{ik}\mid P)}{\lambda\degc(L_{\ell k}\mid P R_{i\ell})}
  =\frac{[P Z_{ik}][T R_{i\ell}][P R_{i\ell}]}
         {[P][T][R_{i\ell}][P R_{i\ell}L_{\ell k}]} .
\]
Thus each old ratio is at most $4^{4s}\theta^{ts}$. For the new column
we have $[Z_{ik}]_W\le([L_{\ell k}]_U)^{ts}\le4^s[L_{\ell k}]_W$.
Maximum degrees multiply in direct powers and cannot increase
under restriction, so
\[
\begin{aligned}
 \degc_W(Z_{ik}\mid P)
 &\le 2^s\big(\lambda_U\degc_U(L_{\ell k}\mid P R_{i\ell})\big)^{ts}\\
 &\le (2\cdot4^3)^s\lambda_W\degc_W(L_{\ell k}\mid P R_{i\ell}).
\end{aligned}
\]
The factor two enters when we select rows of $U^t$, so only the
subsequent $s$-th power acts on it. In
$\lambda\degc(L_{\ell k}\mid P R_{i\ell})$ each numerator factor
$[T],[R_{i\ell}],[P R_{i\ell}L_{\ell k}]$ can lose at most a factor
of $4^s$ by~\eqref{eq:loss}, while the denominator factors
$[T R_{i\ell}]$ and $[P R_{i\ell}]$ cannot exceed their $ts$-th powers. The same argument bounds the two remaining
ratios by $(2\cdot4^3)^s$. Since $2\cdot4^3\le4^4$, $\theta'$ suffices
throughout.
\end{proof}

\begin{lemma}\label{lem:preserve}
If $(U,\theta)$ satisfies the invariant and both input families
are present, we can add one more product column and obtain
$(W,\theta')$ satisfying the invariant for the same $C_x,J$.
\end{lemma}
\begin{proof}
Let $\xi=(\sigma_U(M^{(0)})/\theta^{C_x})^{2^J}/|U|>1$.
Apply Lemma~\ref{lem:power} with $t$ to be chosen below.
The lower bound in~\eqref{eq:loss} for the numerator of
$\sigma_W(M^{(0)})$ and the upper bound for its denominator give
$\sigma_W(M^{(0)})\ge4^{-s}\sigma_U(M^{(0)})^{ts}$.
Together with $|W|\le|U|^{ts}$ and $\theta'=(4^4\theta^t)^s$ we obtain
\[
 \frac{(\sigma_W(M^{(0)})/(\theta')^{C_x})^{2^J}}{|W|}
       \ge\left(\frac{\xi^t}{4^{(1+4C_x)2^J}}\right)^s .
\]
Choosing $t$ with $\xi^t>4^{(1+4C_x)2^J}$ before selecting any rows
makes the last expression greater than one for every subsequent
choice of $s$.
\end{proof}

\subsection{Counting label pairs for a given output}\label{sec:count-pairs}

By Lemma~\ref{lem:preserve} we can construct any finite list of missing
products, inputs first, adding the twelve columns of each family one
at a time. On the resulting totally uniform relation the common
bound $\theta$ covers the four ratios~\eqref{eq:selection} for each new column.

If $f\ge\theta$ bounds the five ratios~\eqref{eq:tests} of $L$ and $R$,
a fixed power of $f$ bounds those of $Z=LR$. A larger $t$ can
absorb a constant loss. Replacing $\theta$ in~\eqref{eq:surplus}
by this power of $f$ could make $\xi\le1$, leaving no strict
inequality to amplify.
We also need bounds on both output degrees of $Z_{ik}$ in
Figure~\ref{fig:paths}. Only
$\degc(Z_{ik}\mid P)$ on the upper path through $X_j$ occurs
in~\eqref{eq:selection}.

Fix the lower label pair. Even when the ratios are bounded by $f$,
the intermediate column $X_j$ can take arbitrarily many values.
Summing over upper pairs counts each output once per compatible pair.
If each output occurs with at least a given fraction of the pairs,
then on average an upper pair admits at least that fraction of the
outputs. By total uniformity every such pair does. The size $r_j$
cancels if we bound the total number of pairs above by a multiple
of $r_j$ and the number per output below by a fraction of $r_j$.

For the lower bound on pairs per output, let $I,D$ be disjoint
sets of base indices. At fixed $X_I$, suppose $S$ has at most $a$
choices and fixing $S,Y$ leaves at most $b$ choices on $X_D$.
If $\tau\le f$, then
\begin{equation*}
 \degc(Y\mid X_I S)\ge\frac{\prod_{v\in D}r_v}{f\,a\,b}.
 \tag{$\ast$}\label{eq:recover}
\end{equation*}
Indeed, by~\eqref{eq:base} and~\eqref{eq:chain},
\[
 \frac{\prod_{v\in D}r_v}{f}\le\degc(X_D\mid X_I)
 \le\degc(SYX_D\mid X_I)\le a\,\degc(Y\mid X_I S)\,b .
\]
By~\eqref{eq:rules} we may drop any of the conditioning columns
in~\eqref{eq:recover}.

Let $A$ be the output, $S$ the fixed columns and $B$ those we wish
to fix as well. Suppose $\tau\le f$ and
\[
 \degc(AS\mid X_I)\le a,\qquad
 \degc(X_D\mid X_I AS B)\le b,\qquad
 \degc(B\mid S)\le c\prod_{v\in D}r_v .
\]
Applying~\eqref{eq:recover} with $AS$ in place of $S$ gives
$\degc(B\mid AS)\ge\prod_{v\in D}r_v/(fab)$. Thus each output
occurs with at least a fraction $1/(fabc)$ of the possible $B$-tuples,
so~\eqref{eq:fibre} gives
\begin{equation*}
 \degc(A\mid S)\le fabc\,\degc(A\mid SB).
 \tag{$\ast\ast$}\label{eq:cancel}
\end{equation*}

In the next three lemmas, the exponents of $f$ need only be
bounded independently of the relation and the run.
Section~\ref{sec:growth} relies on each input comparison
in~\eqref{eq:product-comparison} and the count $\sigma(M)$
in~\eqref{eq:branching} appearing to the first power.

\begin{lemma}[Products]\label{lem:product}
On a non-empty finite totally uniform relation let $f$ bound
$\tau$, the five ratios of $L,R,E$ and the reversal degrees of $E$.
Let $Z$ be a family such that for each $i\ne k$ the four ratios~\eqref{eq:selection}
for $Z_{ik}$ on the two paths of $LR$ are at most $\theta$,
where $1\le\theta\le f$. Then the edge ratios of $Z$ are at most
$f^{13}$ and the degrees for changing either endpoint are at most
$f^{476}$. For all distinct $i,u,k$ the output degree satisfies
$\degc(Z_{ik}\mid R_{iu}L_{uk})\le f^{34}$.
\end{lemma}
\begin{proof}
Fix $i\ne k$, let $j<\ell$ be the two remaining indices, and write
$P=(R_{ij},L_{jk})$ and $T=P X_i X_k$. To bound $\lambda$ we count
how many values of $R_{i\ell}$ are possible within a group.
With $X_i,X_j,X_k$ fixed, the two labels of $P$ have at most
$f^2$ joint choices by~\eqref{eq:label}. Given $X_i,R_{i\ell}$,
there are at most $f$ choices for $X_\ell$ by~\eqref{eq:target}.
Taking $I=\{i,j,k\}$, $D=\{\ell\}$, $S=P$ and $Y=R_{i\ell}$
in~\eqref{eq:recover} gives
\[
 \degc(R_{i\ell}\mid T)\ge\degc(R_{i\ell}\mid TX_j)
 \ge\frac{r_\ell}{f\cdot f^2\cdot f}=\frac{r_\ell}{f^4}.
\]
Since $[R_{i\ell}]\le r_\ell f^2$ by~\eqref{eq:edge-size}, we have
$\lambda\le f^6$.

To pass from $P$ to the lower path in Figure~\ref{fig:paths}, choose
$E_{j\ell}$ in at most $r_\ell f^2$ ways by~\eqref{eq:edge-size}.
It changes the target of $R_{ij}$ to $\ell$ by~\eqref{eq:move-target}, and
its reverse $E_{\ell j}$ changes the source of $L_{jk}$ to $\ell$
by~\eqref{eq:move-source}. Reversal and the two changes each cost
a factor of at most $f$. Since $\degc(R_{i\ell}\mid P)\ge
\degc(R_{i\ell}\mid T)$, the chain rule gives
\[
 \degc(L_{\ell k}\mid P R_{i\ell})
 =\frac{\degc(R_{i\ell} L_{\ell k}\mid P)}{\degc(R_{i\ell}\mid P)}
 \le\frac{r_\ell f^5}{r_\ell/f^4}=f^9 .
\]
Given $X_i,R_{i\ell}$ we recover $X_\ell$ up to $f$ choices.
With $X_k$ we can then find $L_{\ell k}$ by~\eqref{eq:label},
or with $L_{\ell k}$ we can find $X_k$ by~\eqref{eq:target},
in either case up to another $f$ choices. Multiplying the respective
bounds $f^9,f^2,f^2$ by $\theta\lambda\le f^7$ in~\eqref{eq:selection}
gives
\[
 \degc(Z_{ik}\mid P)\le f^{16},\quad
 \degc(Z_{ik}\mid X_iX_k)\le f^9,\quad
 \degc(X_k\mid X_i Z_{ik})\le f^9 .
\]
The last bound gives $\degc(Z_{ik}\mid X_i)\ge r_k/f^{10}$
by~\eqref{eq:recover}, with no extra labels to fix.
As $[Z_{ik}]\le f[L_{\ell k}]\le r_k f^3$ by~\eqref{eq:selection}
and~\eqref{eq:edge-size}, the third edge ratio satisfies
\[
 \frac{[X_i][Z_{ik}]}{[X_i Z_{ik}]}
 =\frac{[Z_{ik}]}{\degc(Z_{ik}\mid X_i)}
 \le\frac{r_k f^3}{r_k/f^{10}}=f^{13}.
\]

For the lower path $P_\ell=(R_{i\ell},L_{\ell k})$ we reverse
the change of intermediate vertex. Now $E_{\ell j}$ changes the
target of $R_{i\ell}$ to $j$, and $E_{j\ell}$ changes the source
of $L_{\ell k}$ to $j$. Choosing $E_{\ell j}$ in at most $r_j f^2$
ways by~\eqref{eq:edge-size}, we obtain as before
$\degc(P\mid P_\ell)\le r_j f^5$. With $X_i,X_k,X_\ell$ fixed, there
are at most $f^2$ choices for $P_\ell$ by~\eqref{eq:label} and $f^9$
for $Z_{ik}$ by the bound on $\degc(Z_{ik}\mid X_iX_k)$. The first label of $P$
and $X_i$ recover $X_j$ up to $f$ choices by~\eqref{eq:target}.
Thus in~\eqref{eq:cancel} we can take $A=Z_{ik}$, $S=P_\ell$,
$B=P$, $I=\{i,k,\ell\}$ and $D=\{j\}$, with $a=f^{2+9}$, $b=f$ and
$c=f^5$. Each output occurs
with at least a fraction $1/f^{18}$ of the possible upper label pairs.
Hence
\[
 \degc(Z_{ik}\mid P_\ell)\le f^{18}\degc(Z_{ik}\mid P_\ell P)
 \le f^{18} f^{16}=f^{34}.
\]

Put $g=f^{34}$. It bounds $\tau$, the five ratios of $L,R,E$,
the three edge ratios of $Z$ and the output degree on both paths
for every ordered pair of endpoints.

To change an endpoint of $Z$, fix distinct $i,j,k$ as
in~\eqref{eq:move-target} and~\eqref{eq:move-source}.
Now $j$ is the endpoint to be replaced and $u$ the remaining vertex.
Write $Z_{ab}$ for the old output, $E_*$ for the connecting label
and $P'$ for the old path. By routing both paths through $u$ we
need only change an endpoint of $L$ or $R$, where the bound is known.
\[
\begin{array}{@{}ccll@{}}
 (a,b)& (Z_{ab},E_*) & P' & \text{New path}\\
 \midrule
 (i,j)&(Z_{ij},E_{jk})&(R_{iu},L_{uj})&(R_{iu},L_{uk})\\
 (j,k)&(Z_{jk},E_{ij})&(R_{ju},L_{uk})&(R_{iu},L_{uk})
\end{array}
\]
In both rows $P'$ has edges $a\to u$ and $u\to b$, so
$[P']\le r_u r_b g^4$ by~\eqref{eq:edge-size}. The same estimate
gives $[Z_{ab}]\ge r_b/g^2$, since it uses only $\tau$ and the
three edge ratios. With $\degc(Z_{ab}\mid P')\le g$ we obtain
\[
 \degc(P'\mid Z_{ab} E_*)\le\degc(P'\mid Z_{ab})
 =\frac{[P']\degc(Z_{ab}\mid P')}{[Z_{ab}]}
 \le\frac{(r_u r_b g^4)g}{r_b/g^2}=r_u g^7 .
\]
Fixing $X_i,X_j,X_k$ fixes both endpoints of each of
$Z_{ab},E_*,Z_{ik}$, leaving at most $g^3$ joint choices
by~\eqref{eq:label}. In both rows the first edge of $P'$ has
a fixed source, so its label leaves at most $g$ choices for $X_u$
by~\eqref{eq:target}. By~\eqref{eq:cancel} with $A=Z_{ik}$,
$S=Z_{ab}E_*$, $B=P'$, $I=\{i,j,k\}$ and $D=\{u\}$, fixing $P'$
reduces the output count by a factor of at most $g\cdot g^3\cdot g\cdot g^7=g^{12}$.
The label $E_*$ changes the target of the $L$-edge in the first row
by~\eqref{eq:move-target} and the source of the $R$-edge in the second
by~\eqref{eq:move-source}. Each of the at most $g$ new label pairs
allows at most $g$ outputs. Hence
\[
 \degc(Z_{ik}\mid Z_{ab} E_*)\le
 g^{12}\degc(Z_{ik}\mid Z_{ab}E_*P')\le g^{12}g^2=g^{14}=f^{476}.\qedhere
\]
\end{proof}

\subsection{Comparing evaluations of a word}

When substituting one product for another inside a word, we need
to count each change of an input label only once. The same
cancellation of intermediate choices will give this control even
if the two outputs were selected on different paths.

\begin{lemma}[Comparison]\label{lem:compare}
On a non-empty finite totally uniform relation suppose $f\ge1$
bounds $\tau$, the five ratios of all families involved and the
output degrees at every multiplication in the indicated evaluations. Then
\begin{equation}\label{eq:product-comparison}
 \Delta(LR,L'R')\le\Delta(L,L')\Delta(R,R')f^{12},
\end{equation}
and
\[
 \max\{\Delta((LM)R,L(MR)),\Delta(LO,O),\Delta(OR,O)\}\le f^{17}.
\]
\end{lemma}
\begin{proof}
Let $P$ be the labels of a path of $m$ edges on distinct vertices
from $i$ to $k$, and write $N_P$ for the product of the sizes of the
$m-1$ intermediate base columns. Suppose two output labels $Z_{ik},Z'_{ik}$
at $i,k$ satisfy $\degc(Z_{ik}\mid P)\le f^h$ and
$\degc(Z'_{ik}\mid P)\le \alpha f^h$. The targets along $P$
are the intermediate vertices and $k$, so~\eqref{eq:edge-size}
gives $[P]\le N_P r_k f^{2m}$ and $[Z_{ik}]\ge r_k/f^2$. Thus
\[
 \degc(P\mid Z_{ik})\le\frac{[P]f^h}{[Z_{ik}]}
 \le\frac{(N_P r_k f^{2m})f^h}{r_k/f^2}=N_P f^{2m+2+h}.
\]
With $X_i,X_k$ fixed the two outputs have at most $f^2$ joint
choices by~\eqref{eq:label}. Given $X_i$ and $P$, we recover the
$m-1$ intermediate vertices in order, each up to $f$ choices
by~\eqref{eq:target}. Applying~\eqref{eq:cancel} with $A=Z'_{ik}$,
$S=Z_{ik}$, $B=P$, $I=\{i,k\}$ and $D$ the set of intermediate
vertices gives
\[
 \degc(Z'_{ik}\mid Z_{ik})\le
 (f\cdot f^2\cdot f^{m-1}\cdot f^{2m+2+h})\,\alpha f^h
 =\alpha f^{3m+4+2h}.
\]

For $LR$ and $L'R'$ use the path of $LR$. Its labels leave at most $\alpha=\Delta(L,L')\Delta(R,R')$ choices for
the labels of the other path, each pair giving at most $f$ outputs. Taking $m=2,h=1$
and exchanging the products for the reverse bound proves
\eqref{eq:product-comparison}.

For either bracketing of $LMR$ the same three edges give the output
in two multiplications. Taking $m=3,h=2,\alpha=1$ gives $f^{17}$.
For the zero family $O_{ik}=X_k$, the first two edge ratios are one
and the third is at most $\tau$ by~\eqref{eq:base}. The path $(X_j,L_{jk})$
for $LO$ leaves at most $f$ choices for $X_k$ by~\eqref{eq:target},
while $(R_{ij},X_k)$ for $OR$ already contains $X_k$. Thus on
each path both the product and $O$ have output degree at most $f$.
Taking $m=2,h=1,\alpha=1$ in both directions gives $f^{12}\le f^{17}$.
\end{proof}

\section{Undecidability of MMI and Its Consequences}\label{sec:growth}

If~\eqref{eq:cost-mmi} fails on a non-halting input, we choose $J$
as in~\eqref{eq:surplus}. Section~\ref{sec:products} supplies a
single relation $W$ with the products needed for those $J$ steps,
on which~\eqref{eq:surplus} still holds. We want the label count
at each step to be at least the square of the preceding count,
but may lose a factor that is a power of the common bound $\theta$.

Each subsequent squaring doubles the exponent of a loss, so the
same loss one step later requires only half as much compensation
in the initial exponent. By balancing the products we keep the
exponent at each step polynomial in the step number. We can thus
compute a single $C_x$ that covers the losses over every finite
prefix.

\subsection{Counting the two branches}\label{sec:branches}

In~\eqref{eq:matrix} the zero lower-left block forces
$\operatorname{rank}M\ge2\operatorname{rank}D$, giving
$\sigma(M)\ge\sigma(D)^2$ by~\eqref{eq:matrix-rank}.
On $W$ we use the lower-left product to reduce the two diagonal
counts to a joint count for $L_1M$ and $L_2M$. Their paths share
one label of $M$.

\begin{lemma}[Branching]\label{lem:branching}
In a non-empty finite totally uniform relation let $N_b$ be the
output of $L_bM$ for $b=1,2$, and $Z^{(b,c)}$ the output of $N_bR_c$
for $(b,c)\in\{(1,1),(2,2),(2,1)\}$. Suppose $f\ge1$ bounds $\tau$,
the five ratios of $E$ and of all these families, and the
output degrees of the five products. Then
\begin{equation}\label{eq:branching}
 \sigma(Z^{(1,1)})\sigma(Z^{(2,2)})
 \le \sigma(M)\Delta(Z^{(2,1)},O)\,f^{30}.
\end{equation}
\end{lemma}

\begin{proof}
On the edge from $X_1$ to $X_2$ each block $(b,c)$ contributes
the label $Z^{(b,c)}_{12}$. For paths through $X_u$, with
$u\notin\{1,2\}$, write
\[
 \Lambda_c=(R_c)_{1u},\qquad \Gamma_b=(N_b)_{u2},\qquad
 \delta=\Delta(Z^{(2,1)},O).
\]
To bound the choices of $Z^{(b,b)}_{12}$ at a fixed target $X_2$,
we count the second labels $\Gamma_b$ after fixing the first label
$\Lambda_b$.
At fixed $X_1,X_2$ the diagonal label has at most $f$ values
by~\eqref{eq:label}. Given $X_1,\Lambda_b$, there are at most
$f$ choices for $X_u$ by~\eqref{eq:target}, and
$[\Lambda_b]\le r_u f^2$ by~\eqref{eq:edge-size}. Taking
$A=Z^{(b,b)}_{12}$, $S=X_2$, $B=\Lambda_b$, $I=\{1,2\}$ and $D=\{u\}$
in~\eqref{eq:cancel}, we see that fixing $\Lambda_b$ reduces the
diagonal count by a factor of at most $f\cdot f\cdot f\cdot f^2=f^5$.
Adjoining $\Gamma_b$ by~\eqref{eq:chain} leaves at most $f$ choices
for the output, so
\[
 \sigma(Z^{(b,b)})\le f^5\degc(Z^{(b,b)}_{12}\mid X_2\Lambda_b)
 \le f^6\degc(\Gamma_b\mid X_2\Lambda_b).
\]

To count $\Gamma_1,\Gamma_2$ together, we ask how many choices
for $\Gamma_2$ remain at fixed $X_2,\Lambda_1$. In the matrix model
there is just one. Indeed, $\Lambda_1=X_u-R_1X_1$ and the zero
lower-left block $N_2R_1=0$ give
$\Gamma_2=X_2-N_2X_u=X_2-N_2\Lambda_1$.

On $W$ we first count in the opposite direction.
The lower-left path $\Lambda_1,\Gamma_2$ leaves at most $f$ choices for
$Z^{(2,1)}_{12}$, hence at most $f\delta$ for $O_{12}=X_2$.
At fixed $X_1,X_u$ there are at most $f$ choices for $\Lambda_1$
by~\eqref{eq:label}. Thus~\eqref{eq:recover} with $I=\{1,u\}$, $D=\{2\}$,
$S=\Lambda_1$ and $Y=X_D=X_2$ gives $\degc(X_2\mid\Lambda_1)\ge r_2/f^2$.
By~\eqref{eq:fibre} and~\eqref{eq:edge-size},
\[
 \degc(\Gamma_2\mid X_2\Lambda_1)
 \le\frac{[\Gamma_2]\degc(X_2\mid\Lambda_1\Gamma_2)}
          {\degc(X_2\mid\Lambda_1)}
 \le\frac{(r_2 f^2) f\delta}{r_2/f^2}=f^5\delta.
\]
We can now choose $\Gamma_2$ first when counting $\Gamma_1$.
By~\eqref{eq:chain} and~\eqref{eq:rules},
\[
\begin{aligned}
 \degc(\Gamma_1\mid X_2\Lambda_1)
 &\le \degc(\Gamma_1\Gamma_2\mid X_2\Lambda_1)\\
 &=\degc(\Gamma_2\mid X_2\Lambda_1)
    \degc(\Gamma_1\mid X_2\Lambda_1\Gamma_2)\\
 &\le f^5\delta\,\degc(\Gamma_1\mid X_2\Gamma_2).
\end{aligned}
\]
Dropping $\Lambda_2$ from the second diagonal bound and multiplying,
we obtain
\[
\begin{aligned}
 \sigma(Z^{(1,1)})\sigma(Z^{(2,2)})
 &\le f^{17}\delta\,\degc(\Gamma_1\mid X_2\Gamma_2)
                    \degc(\Gamma_2\mid X_2)\\
 &= f^{17}\delta\,\degc(\Gamma_1\Gamma_2\mid X_2).
\end{aligned}
\]

The paths for $N_1,N_2$ through the remaining vertex $X_\ell$
share $M_{u\ell}$. To count this label using $\sigma(M)$, we start
from $M_{12}$ at fixed $X_2$. We fix $E_{u1}$ to change the source
to $u$. Fixing $X_\ell$ bounds the choices for the target change
$E_{2\ell}$ and both final labels $(L_b)_{\ell2}$.
At fixed $X_u,X_2$ there are at
most $f^2$ choices for $\Gamma_1,\Gamma_2$ by~\eqref{eq:label}.
The tuple $E_{u1}X_\ell$ supplies $X_\ell$ directly and recovers
$X_1$ from $X_u$ up to $f$ choices by~\eqref{eq:target}.
Since $[E_{u1}X_\ell]\le r_1r_\ell f^2$ by~\eqref{eq:edge-size},
\eqref{eq:cancel} with $A=\Gamma_1\Gamma_2$, $S=X_2$, $B=E_{u1}X_\ell$,
$I=\{u,2\}$ and $D=\{1,\ell\}$ gives a factor of
$f\cdot f^2\cdot f\cdot f^2=f^6$. Thus
\[
 \degc(\Gamma_1\Gamma_2\mid X_2)
 \le f^6\degc(\Gamma_1\Gamma_2\mid X_2 E_{u1} X_\ell).
\]

Given $X_2,E_{u1},X_\ell$, the three labels $E_{2\ell},(L_1)_{\ell2},(L_2)_{\ell2}$
have at most $f^3$ joint choices by~\eqref{eq:label}. We choose
$M_{12}$ once for both paths, in at most $\sigma(M)$ ways.
Changing its source by~\eqref{eq:move-source} gives $M_{u2}$, and
changing the target of $M_{u2}$ by~\eqref{eq:move-target} gives $M_{u\ell}$,
each up to $f$ choices. Each pair $M_{u\ell},(L_b)_{\ell2}$
then leaves at most $f$ choices for $\Gamma_b$. Hence
\[
 \degc(\Gamma_1\Gamma_2\mid X_2 E_{u1} X_\ell)
 \le f^3\cdot\sigma(M)\cdot f\cdot f\cdot f^2=f^7\sigma(M).
\]
Combining the three bounds gives~\eqref{eq:branching} with exponent $17+6+7=30$.
\end{proof}

\subsection{Rewriting a word in context}\label{sec:rewrites}

To apply Lemma~\ref{lem:branching} repeatedly we need both diagonal
products to represent the preceding configuration. They do so
after the rewrites of Lemma~\ref{lem:step}. Fix a prefix of $J$
machine steps. For each word in these rewrites we use a
\emph{balanced evaluation}, splitting the word recursively into
halves, the shorter half first.
Write $M^{(j)}$ for the output of $D_{C_j}$. This convention gives
the tree of $M^{(0)}$ in Definition~\ref{def:cost}, and adjacent
steps use the same $M^{(j)}$. At step $j$ we form the five products
of Lemma~\ref{lem:branching} with $M=M^{(j+1)}$, using the same
$N_2$ in $Z^{(2,2)}$ and $Z^{(2,1)}$.

Before selecting rows we list the products needed for the three
rewrites at each step, including those with a zero factor in context
and the temporary products used in Lemma~\ref{lem:context}.
The temporary products depend only on the bracketings. Each rewrite
is finite by Lemma~\ref{lem:step}, and there are only finitely many
ways of bracketing each word and its subwords. Starting from $G$, we can
therefore list the missing products with inputs before outputs.
Their number does not enter the exponent $C_x$.

We work on a non-empty finite totally uniform relation $W$ containing
$G$ and the columns of all listed products, with a common bound
$\theta$ as in Definition~\ref{def:invariant}.

The exponent can grow by a constant factor at each level of the
evaluation tree. For $K=512=2^9$ and a node of height $v$, the five
ratios of its family and, at an internal node, its output degrees
are at most $\theta^{K^v}$. At the nodes already in $G$, including
those of $M^{(0)}$, these quantities are at most $\theta$.
The same bound holds for the five ratios of the zero leaf $O$
by Section~\ref{sec:products}. At a new node of height $v$,
$f=\theta^{K^{v-1}}$ bounds the five ratios of both inputs by induction.
Definition~\ref{def:invariant} bounds $\tau$, the ratios and reversal degrees
of $E$ and the ratios~\eqref{eq:selection} of the new columns by $\theta\le f$.
Lemma~\ref{lem:product} thus gives an exponent of at most $476K^{v-1}\le K^v$.
For a left-to-right evaluation this bound
on the exponent grows exponentially in the word length $n$,
whereas a balanced tree gives $K^{\lceil\log_2 n\rceil}\le K^{\log_2 n+1}=Kn^9$. A subword to be replaced
need not be a subtree, so we must also control the heights reached
when changing brackets.

\begin{lemma}[Rewriting in context]\label{lem:context}
There is a computable polynomial $\Pi$ with non-negative integer
coefficients such that applying one equation in context, including
absorption by zero, gives a comparison factor $\Delta$ of at most
$\theta^{\Pi(n)}$ between the balanced outputs whenever both words have
length at most $n$, for $n\ge1$. The same bound covers rebracketing up to three balanced
blocks of total length at most $n$ into one balanced word, and the
factor $f^{30}$ in~\eqref{eq:branching} for
$f=\theta^{K^{\lceil\log_2 n\rceil+2}}$.
\end{lemma}

\begin{proof}
Let $h_0$ bound the heights of the trees for the two sides of
the fixed machine equations in Definition~\ref{def:cost}.
This bound is independent of $x$. For $n\ge1$, put
\[
 h=\lceil\log_2 n\rceil,\qquad h_*=h+h_0+2,\qquad \eta=K^{h_*+2}.
\]
For products of height at most $h_*+1$, the extra factors in
Lemma~\ref{lem:compare} have exponent at most $17K^{h_*+1}\le\eta$.
Since each input factor occurs to the first power
in~\eqref{eq:product-comparison}, their exponents simply add.

To compare two evaluations of a word we make its last letter
the right child of each root. The left subtrees then evaluate
the same shorter prefix.

Let $\mathcal T$ have height $v\le h_*$ and at least two leaves.
Delete its last leaf $a$ and suppress the parent, keeping the
evaluations off the rightmost path and using listed products at
the changed nodes. The remaining tree $\mathcal T^-$ has height
at most $v$. Write $\mathcal T^-a$ for the tree with left subtree
$\mathcal T^-$ and right leaf $a$. We claim that
\[
 \Delta(\mathcal T,\mathcal T^-a)\le\theta^{2v\eta}.
\]
We induct on $v$. If $a$ is the right child of the root, reuse
the original product. Otherwise write $\mathcal T=\mathcal A\mathcal B$.
By induction and~\eqref{eq:product-comparison}, replacing $\mathcal B$
by $\mathcal B^-a$ costs at most $(2(v-1)+1)\eta$ in the exponent.
One rotation adds at most $\eta$. The trees before and after
this rotation, $\mathcal A(\mathcal B^-a)$ and $(\mathcal A\mathcal B^-)a$,
have height at most $v+1$ since $\mathcal A,\mathcal B^-$ have height
at most $v-1$.

If $\mathcal T,\mathcal T'$ evaluate the same $m$-letter word
($m\ge2$) and have height at most $h_*$, the last letter has the
same family in both. By the claim,~\eqref{eq:rho} and~\eqref{eq:product-comparison},
\[
 \Delta(\mathcal T,\mathcal T')\le
 \theta^{(4h_*+1)\eta}\Delta(\mathcal T^-,(\mathcal T')^-).
\]
Only the shorter trees recur, both still of height at most $h_*$.
Stopping at one leaf gives an exponent of at most
$(m-1)(4h_*+1)\eta$ for a word of length $m\le n$.

For an equation in context, attach the same balanced prefix
$\mathcal P$ and then the same balanced suffix $\mathcal S$ to
each side, omitting empty factors. These trees have height at most
$h_*$. The directional degrees in $\Omega_W$ give a comparison factor
of at most $\theta$ before attachment, hence at most $\theta^{1+2\eta}$
afterwards by~\eqref{eq:product-comparison}.
If one side is zero, we also compare the result of attaching the
context to $O$ with $O$ itself. Since $\Delta(\mathcal S,\mathcal S)=1$,
Lemma~\ref{lem:compare} and~\eqref{eq:rho} give
\[
\begin{aligned}
 \Delta((\mathcal P O)\mathcal S,O)
 &\le \Delta((\mathcal P O)\mathcal S,O\mathcal S)\,\Delta(O\mathcal S,O)\\
 &\le \bigl(\Delta(\mathcal P O,O)\theta^\eta\bigr)\theta^\eta
 \le \theta^{3\eta}.
\end{aligned}
\]
This gives $1+2\eta+3\eta\le6\eta$. Comparing each side with its
balanced evaluation adds at most $(n-1)(4h_*+1)\eta$ per side,
giving a total exponent of at most
\[
 \bigl(2(n-1)(4h_*+1)+6\bigr)\eta .
\]
Three balanced blocks give height at most $h+2$, so this also covers
their rebracketing and the branching exponent $30K^{h+2}\le\eta$.
Since $K^h\le K n^9$ and $h\le n$, we may take
\[
 \Pi(n)=10(n+h_0+4)^2 K^{h_0+5} n^9 .\qedhere
\]
\end{proof}

\subsection{Recovering repeated squaring}\label{sec:squaring}

Write $\sigma_j=\sigma_W(M^{(j)})$. At step $j<J$, the diagonal
products rewrite to $M^{(j)}$ and the lower-left product rewrites
to zero. With $n_j=4+2(m_x+5(j+1))$ as in Lemma~\ref{lem:step},
the five product trees have height at most $\lceil\log_2 n_j\rceil+2$.
Taking $f=\theta^{K^{\lceil\log_2 n_j\rceil+2}}$ in
Lemma~\ref{lem:branching} and applying~\eqref{eq:rho}, we obtain
\[
 \sigma_j^2\le \sigma_{j+1}\,
 \Delta(Z^{(1,1)},M^{(j)})\Delta(Z^{(2,2)},M^{(j)})
 \Delta(Z^{(2,1)},O)\,f^{30}.
\]
Each rewrite requires one initial change of bracketing and at most
$n_j^2$ replacements by Lemma~\ref{lem:step}.
Lemma~\ref{lem:context} bounds the exponent for each change or
replacement and for $f^{30}$ by $\Pi(n_j)$. Hence
\begin{equation}\label{eq:growth}
 \sigma_j^2\le \sigma_{j+1}\,\theta^{g_x(j)},\qquad
 g_x(j)=\bigl(3(n_j^2+1)+1\bigr)\Pi(n_j).
\end{equation}
Since $n_j$ is linear in $j$, $g_x$ is a polynomial in $j$ with
non-negative integer coefficients computable from $x$ alone.
The loss at step $j$ is squared $J-1-j$ more times. Raising
each inequality~\eqref{eq:growth} to the power $2^{J-1-j}$ and
multiplying cancels all intermediate counts, giving
\[
 \sigma_0^{2^J}\le \sigma_J\,
 \theta^{\sum_{j=0}^{J-1}2^{J-1-j}g_x(j)} .
\]
For example, suppose the loss exponent at step $j$ were $j$.
Then $j2^{J-1-j}$ counts binary strings of length $J$ whose second
one is at position $j+1$. There are $j$ choices for the first one
and the suffix is arbitrary. Each string is counted at most once,
so the sum is at most $2^J$.

\begin{lemma}\label{lem:discount}
From a polynomial $g_x$ with non-negative integer coefficients
we can compute an integer $C_x\ge0$ such that for every $J\ge1$,
\[
 \sum_{j=0}^{J-1}2^{J-1-j}g_x(j)\le 2^J C_x .
\]
\end{lemma}
\begin{proof}
Write $g_x(j)=\sum_k c_k\binom{j}{k}$ with non-negative integer
coefficients. To expand $j^r$, count maps from an $r$-element set
to a $j$-element set by the size $k$ of their image. Each choice
of the image gives the same computable number of surjections.

Now count binary strings of length $J$ by the position of their
$(k+1)$-st one.
Choosing the $k$ earlier ones and the suffix gives
$\binom{j}{k}2^{J-1-j}$ strings for position $j+1$. Summing over
$j$ counts exactly the strings with at least $k+1$ ones, at most
$2^J$ strings. Thus $C_x=\sum_k c_k$ suffices.
\end{proof}

\begin{proof}[Proof of Theorem~\ref{thm:mmi}]
Given $x$, compute the original columns $G$ of Definition~\ref{def:cost}
and apply Lemma~\ref{lem:discount} to $g_x$ in~\eqref{eq:growth}.
The resulting exponent $C_x$ is positive since $c_0=g_x(0)>0$.
Expand $\Omega_U^{C_x}/\sigma_U(M^{(0)})$ as a ratio of products of projection
sizes on $G$. List each column set once per occurrence in the
numerator on the left of~\eqref{eq:monomials} and each occurrence
in the denominator on the right, omitting the empty set, whose
projection has size one.

Suppose $\mathcal M$ runs forever on $x$ and the comparison fails
on a non-empty finite totally uniform relation $U_0$. Since
$\sigma_{U_0}(M^{(0)})>\theta_0^{C_x}$ for $\theta_0=\Omega_{U_0}$, we can choose
$J$ so that $(U_0,\theta_0)$ satisfies~\eqref{eq:surplus}.
Fix the products of the first $J$ steps as above. Applying
Lemma~\ref{lem:preserve} successively to the missing columns gives
one finite totally uniform relation $W$ with common bound $\theta$. The inequality
\eqref{eq:surplus} still holds on $W$, while~\eqref{eq:growth}
and Lemma~\ref{lem:discount} give
\[
 |W|<\left(\frac{\sigma_0}{\theta^{C_x}}\right)^{2^J}
 \le\sigma_J\le |W|.
\]
The last inequality holds because the number of distinct values of
$M^{(J)}_{12}$ at a fixed $X_2$ cannot exceed the number of rows.

If $\mathcal M$ halts, the matrices of Lemma~\ref{lem:finite} give
a binary linear relation $U$ with $\Omega_U=1$ and
$\sigma_U(M^{(0)})\ge2$. The right-hand side of~\eqref{eq:monomials} is then
at least twice the left-hand side. This gives a computable many-one reduction from non-halting
to MMI. For the \cce{} upper bound we enumerate non-empty relations
over successively larger finite domains and compare the two
products on those that are totally uniform.
\end{proof}

\subsection{Containment under both bag semantics}\label{sec:return}

\begin{proof}[Proof of Theorem~\ref{thm:main}]
Given $x$, use the two lists of Theorem~\ref{thm:mmi} to build
the queries~\eqref{eq:pair}. If $\mathcal M$ runs forever on $x$,
the MMI holds on every non-empty finite totally uniform relation,
so Corollary~\ref{cor:arithmetic} gives both $q\sqbs p$ and $q\sqbb p$.
If $\mathcal M$ halts, the binary linear relation $U$ supplied by
the same theorem is totally uniform. The right product is
at least twice the left, so~\eqref{eq:count} gives
\[
 \frac{p(I_U)}{q(I_U)}
 =\frac{\prod_i [A_i]_U}{\prod_j [B_j]_U}
 \le \frac12,\qquad q(I_U)\ge2p(I_U)>0 .
\]
This single set instance witnesses failure under both semantics.
The queries are acyclic, Boolean and constant-free by
Section~\ref{sec:pair}. The construction is computable, and
enumerating finite instances recognises non-containment.
\end{proof}

In a \emph{junction tree}~\cite{AKKNS} the nodes are maximal cliques
of the graph joining variables occurring in a common atom. The nodes
containing each variable form a connected subtree. In~\eqref{eq:pair}
each $\mathsf R$-atom contains all the variables of its attached
$\mathsf T_i$-atoms, so the sets $B_j$ control the intersections
between the cliques of the star.

\begin{corollary}\label{cor:two}
Theorem~\ref{thm:main} holds even when the containing query admits
a junction tree in which adjacent cliques share at most two variables.
\end{corollary}

Pairing columns bounds $|B_j|$ by two but leaves the arity of $\mathsf{R}$
unbounded (Appendix~\ref{app:two}). Allowing cycles, Jayram, Kolaitis
and Vee~\cite[Theorem~1 and Corollary~2]{JKV06} reduce containment to
a single binary relation. Appendix~\ref{app:binary} gives an encoding
preserving both counts on the set witness above.

\begin{corollary}\label{cor:binary}
For constant-free Boolean CQs over a single binary relation,
containment is \cce-complete under both bag semantics. One reduction
maps $x$ to a pair $q,p$ with $q\sqbb p$ if $\mathcal M$ runs forever
on $x$ and $q(I)\ge2p(I)>0$ on some set instance $I$ if it halts.
\end{corollary}

\subsection{Linear rank inequalities}\label{sec:linear}

When the relation is linear over a finite field $\mathbb F$, every
projection size is a power of $|\mathbb F|$. Comparing products then
amounts to comparing sums of ranks. For the lists in~\eqref{eq:monomials}
write
\begin{equation}\label{eq:form}
          \Phi(r)=\sum_{i=1}^k r(A_i)-\sum_{j=1}^n r(B_j).
\end{equation}
Every integer linear form in non-empty coordinates arises this way
by repeating sets according to their coefficients.

\begin{corollary}\label{cor:rank}
Fix a finite field $\mathbb F$. Given $m\ge1$ and an integer
linear form $\Phi$, it is \cce-complete to decide whether $\Phi(r_{\mathcal W})\ge0$
for every tuple $\mathcal W=(W_1,\ldots,W_m)$ of subspaces of a common
finite-dimensional vector space over $\mathbb F$, where
$r_{\mathcal W}(S)=\dim_{\mathbb F}\sum_{i\in S}W_i$.
\end{corollary}
\begin{proof}
Choose matrices $F_i$ with row spaces $W_i\subseteq\mathbb F^N$.
The relation $U=\{(F_1v,\ldots,F_mv):v\in\mathbb F^N\}$ is totally
uniform. The rank of the matrix obtained by stacking the $F_i$ for
$i\in S$ is $r_{\mathcal W}(S)$, so
$[S]_U=|\mathbb F|^{r_{\mathcal W}(S)}$. For the form $\Phi_x$ of the two
lists computed from $x$, the ratio of the two products is therefore
$|\mathbb F|^{\Phi_x(r_{\mathcal W})}$. On a non-halting input,
Theorem~\ref{thm:mmi} gives $\Phi_x(r_{\mathcal W})\ge0$ for every such tuple.

On a halt, the partial basis maps of Lemma~\ref{lem:finite} solve
the equations over $\mathbb F$ as well. For matrices of order $N'$,
let $U$ be the joint image of the maps on $\mathbb F^{4N'}$
defining the columns of $G$. Since $E_{ji}=-E_{ij}$ and
each product identity still holds, $\Omega_U=1$. An
image of rank $d$ has $|\mathbb F|^d$ elements, so
$\sigma_U(M^{(0)})=|\mathbb F|^{\operatorname{rank}D_{C_0}}$.
For the row spaces of these maps we obtain
$\Phi_x(r_{\mathcal W})=-\operatorname{rank}D_{C_0}\le-1$.
Enumerating matrices over $\mathbb F$ detects violations.
\end{proof}

\ifwithiip
\subsection{The information inequality problem}\label{sec:information}

We now read the same two lists as an inequality in joint entropies.
For a tuple $X$ of random variables on finite alphabets, write
$\mu_A$ for the distribution of $X_A$ and
$H_X(A)=-\sum_{b:\,\mu_A(b)>0}\mu_A(b)\log_2\mu_A(b)$ for its
Shannon entropy in bits. If $X$ is a uniformly chosen row of a totally
uniform relation $U$ on $V$, every projection is uniform, since
each $b\in\pi_A U$ has probability
$\degc_U(V\mid A{=}b)/|U|=1/[A]_U$. Thus $H_X(A)=\log_2[A]_U$
for all $A$ at once, and~\eqref{eq:count} gives
\begin{equation}\label{eq:exact}
            \log_2\frac{p(I_U)}{q(I_U)}=\Phi(H_X).
\end{equation}
In the two-row example~\eqref{eq:tiny}, $x$ is constant
and $y$ is a fair bit. The four matches of $q$ and two of $p$
therefore give $\log_2(2/4)=H_X(x)-H_X(y)=-1$.

\newpage
Chan~\cite[Theorems~4.1--4.2 and Section~5]{Chan01} showed that
validity on totally uniform relations suffices for validity on all
finite joint distributions. Suppose a finite distribution violates
the inequality strictly. By continuity of entropy, some rational
distribution on the same alphabets also violates it. Take $X$ with
this distribution and let $t$ run through multiples of a common
denominator. Let $U_t$ consist of all sequences in which each joint
outcome $v$ occurs $t\mu_V(v)$ times. This frequency class is totally
uniform by Section~\ref{sec:powers}. The strings on
$A$ are exactly those with frequencies $\mu_A$, since every ordering
of their entries extends to an ordering of the full rows.
When we apply Stirling's formula $\log_2(m!)=m\log_2(m/e)+O(\log(m+1))$
to the positive counts, the terms in $t\log_2(t/e)$ cancel
since $\sum_b\mu_A(b)=1$. Thus
\[
 \frac{1}{t}\log_2[A]_{U_t}
 =\frac1t\log_2\frac{t!}{\prod_b(t\mu_A(b))!}
 \longrightarrow H_X(A)
\]
for all $A$ at once~\cite[Section~3]{BB12}. Hence $U_t$ witnesses
the violation for all sufficiently large such $t$. This gives the single-form case
of~\cite[Lemma~4.11]{AKKNS}.

\begin{theorem}\label{thm:canonical}
Under either bag semantics, containment for the family of query pairs
in~\eqref{eq:pair} is many-one equivalent to the information inequality
problem (IIP). For an integer form $\Phi$ as in~\eqref{eq:form},
the queries built from its two lists satisfy
\[
 q\sqbs p\quad\Longleftrightarrow\quad q\sqbb p
 \quad\Longleftrightarrow\quad
 \Phi(H_X)\ge0\ \text{for every finite joint distribution of }X.
\]
\end{theorem}
\begin{proof}
By Corollary~\ref{cor:arithmetic} and~\eqref{eq:exact}, both
containments amount to validity on totally uniform relations.
The preceding argument extends validity to all finite joint
distributions. The atom and join columns give the two lists
effectively. Conversely, expanding the coefficients and omitting
the empty set, whose entropy is zero, gives the lists for any IIP
instance.
\end{proof}

\begin{proof}[Proof of Theorem~\ref{thm:information}]
The hard instances in the proof of Theorem~\ref{thm:main} belong
to this family. Reading off their lists gives $\Phi_x$, which is
valid on every finite distribution if $\mathcal M$ runs forever on $x$.
If it halts, the set witness there has $q(I_U)\ge2p(I_U)>0$.
A uniform row of the binary linear relation $U$ has a binary linear
distribution, since all preimages of its defining map have the same
size. Thus $\Phi_x(H_X)=\log_2(p(I_U)/q(I_U))\le-1$.
The \cce{} upper bound of Abo Khamis et al.~\cite[Theorem~7]{DIP20}
also follows here by enumerating the non-empty finite totally uniform relations in
Corollary~\ref{cor:arithmetic}.
\end{proof}

\fi
\section{Conclusions}\label{sec:discussion}

For our stars, containment reduces to comparing two monomials.
The difficulty lies in which values their factors can take together.
When the factors range over projection sizes of arbitrary relations,
fractional covers decide the comparison (Proposition~\ref{prop:arbitrary}).
The comparison that characterises containment is restricted to
totally uniform relations. There the quotient $[AB]/[B]$ counts the choices on $A$ at
\emph{every} fixed tuple on $B$. We can therefore multiply successive
counts along a path (Lemma~\ref{lem:counts}) and express the number
of outputs for a given pair of labels in terms of projection sizes.
\ifwithiip
Taking logarithms of the two monomials gives one linear information
inequality, and every instance of IIP arises from a choice of
projections and joins (Theorem~\ref{thm:canonical}).
\fi

The effect of restricting the containee is particularly clear from
the size of a counterexample. When two inclusion chains cover its
projections, two rows suffice to witness every failure, however
many pairs of variables cross and whatever the joins of the star
(Proposition~\ref{prop:grid}). With unrestricted projections, no
computable function of the two lists bounds the number of rows
needed in a canonical counterexample (Theorem~\ref{thm:mmi}).
Does undecidability already arise for some fixed number of chains?

On the containing side, grouping columns limits the intersections
of adjacent cliques in a junction tree to two variables while keeping
both queries acyclic (Corollary~\ref{cor:two}). The centre and all
the arms still share a relation symbol $\mathsf R$ whose arity
grows with the construction.
Encoding all facts over a single binary relation introduces cycles
(Corollary~\ref{cor:binary}). Can both queries remain acyclic over
a schema of bounded arity?

\label{end:main}
\clearpage
\bibliographystyle{ACM-Reference-Format}
\bibliography{References-CorrectBib,additional}

\appendix
\section{Comparing Products of Projection Sizes}\label{app:tables}

\subsection{Arbitrary relations}\label{app:arbitrary}

\begin{proof}[Proof of Proposition~\ref{prop:arbitrary}]
If $n=0$, the empty right product is one and there are no columns to
cover. If $n>0$ and $k=0$, no cover exists and two rows differing in
every column violate the comparison.

For $k,n>0$, suppose first that the weights $\lambda_{ij}$ satisfy
the stated constraints. For each $j$, the sets $A_i\cap B_j$ with
weights $\lambda_{ij}$ fractionally cover $B_j$. The join of the
projections of $U$ onto these sets contains $\pi_{B_j}U$, so the
fractional edge cover bound~\cite{AGM13} gives
\[
 [B_j]_U\le\prod_i [A_i\cap B_j]_U^{\lambda_{ij}}
 \le\prod_i [A_i]_U^{\lambda_{ij}} .
\]
Multiplying over $j$ proves the comparison for every $U$, since
each left factor is at least one and $\sum_j\lambda_{ij}\le1$.

Conversely, if the constraints are infeasible, Farkas' lemma gives
non-negative weights $y_i$ for the budgets and $w_{jv}$ for the
coverage requirements $v\in B_j$. Writing
$w_j(S)=\sum_{v\in S\cap B_j}w_{jv}$, the conditions on the coefficients
of $\lambda_{ij}$ and on the right-hand sides are respectively
\[
 w_j(A_i)\le y_i\quad\text{for all }i,j,\qquad
 \sum_j w_j(B_j)>\sum_i y_i .
\]
The system admits a rational certificate, which we scale to integers.
To realise the weights we construct one Cartesian product for each
$j$. For an integer $t$ with $2^t>n^k$, the $j$-th product
has $2^{t w_{jv}}$ values in column $v\in B_j$ and one value in each
other column. In their union $U$, the $j$-th product alone gives
$[B_j]_U\ge2^{t w_j(B_j)}$, whereas all $n$ products together give
$[A_i]_U\le n2^{t y_i}$. The integer gap is at least one, so
\[
 \prod_j [B_j]_U\ge2^{t\sum_j w_j(B_j)}
 > n^k 2^{t\sum_i y_i}\ge\prod_i [A_i]_U.
\]
Thus feasibility decides validity. For explicitly listed factors
the linear programme has $kn$ variables and $k+\sum_j|B_j|$
constraints besides non-negativity, so the test runs in polynomial time.
\end{proof}

\subsection{Nested projections}\label{app:chain}

\begin{proposition}\label{prop:chain}
If $A_1\subseteq\cdots\subseteq A_k$, then~\eqref{eq:monomials}
holds for every non-empty finite totally uniform relation if and only
if there is an injection
$\chi\colon\{1,\ldots,n\}\to\{1,\ldots,k\}$ with
$B_j\subseteq A_{\chi(j)}$ for every $j$.
\end{proposition}
\begin{proof}
Such an injection implies~\eqref{eq:monomials} by projection monotonicity.
Conversely, each $B_j$ has a suffix of eligible positions, possibly empty.
If there is no injection, Hall's theorem gives a non-empty set of indices
whose eligible positions together form a suffix $\{t+1,\ldots,k\}$ of
smaller cardinality than this set. With $A_0=\varnothing$, every one of
the selected $B_j$ meets $V\setminus A_t$. Two rows agreeing precisely
on $A_t$ form a totally uniform relation. At most $k-t$ left factors
are two, whereas more than $k-t$ right factors are two. All other
factors are one, contradicting~\eqref{eq:monomials}.
\end{proof}

\subsection{Two chains of projections}\label{app:twochains}

\begin{proof}[Proof of Proposition~\ref{prop:grid}]
Fix a totally uniform relation with projection sizes $[S]$.
For each two-row relation below we choose a weight $w\ge1$.
It contributes $w$ if $S$ distinguishes its rows and one otherwise.
The product $g(S)$ of these factors will be at least $[S]$, with
equality on both chains. Thus a strict violation persists for $g$,
so some weight greater than one has a larger exponent on the right
than on the left. Its two-row relation already violates the MMI.

The lower bound in~\cite[Lemma~3.13]{AKKNS} is exact on singletons
and the full set. Our weights are related to the decomposition for
products of chains in~\cite[Section~6]{Har18}, but we also need an
upper bound outside the grid of unions of the two chains.

Adding endpoints as needed, write $\varnothing=D_0\subset\cdots
\subset D_r=V$ and $\varnothing=E_0\subset\cdots\subset E_s=V$.
Put $G_{i,j}=D_i\cup E_j$. At $(i,j)$ take two rows agreeing
precisely on $G_{i-1,j-1}$, omitting positions where this is $V$.
Write $\delta_i(j)=\degc(D_i\mid G_{i-1,j})=[G_{i,j}]/[G_{i-1,j}]$.
The following weights are at least one by~\eqref{eq:rules} and
symmetric in the chains.
\[
 w_{ij}=\frac{\delta_i(j-1)}{\delta_i(j)}
 =\frac{[G_{i,j-1}][G_{i-1,j}]}{[G_{i-1,j-1}][G_{i,j}]},
 \qquad
 g(S)=\prod_{\substack{1\le i\le r,\ 1\le j\le s\\
                         S\not\subseteq G_{i-1,j-1}}}w_{ij}.
\]
For $S\subseteq V$ let $t_i$ be the least $t\ge0$ with
$S\subseteq G_{i-1,t}$. Only the first $t_i$ factors in row $i$
contribute, with product $\delta_i(0)/\delta_i(t_i)$.
Since $D_{i-1}\cup S\subseteq G_{i-1,t_i}$,~\eqref{eq:rules} gives
$\delta_i(t_i)\le\degc(D_i\mid D_{i-1}S)=[D_i S]/[D_{i-1}S]$. Multiplying over the rows
cancels consecutive sizes, giving
\[
 g(S)=\prod_{i=1}^r\frac{\delta_i(0)}{\delta_i(t_i)}
 \ge \frac{[V]}{[\varnothing]}\frac{[S]}{[V]}=[S].
\]
For $S=D_h$, rows after $h$ contribute nothing. Since $w_{ij}\ge1$ and $\delta_i(s)=1$,
\[
 g(D_h)\le\prod_{i=1}^h\prod_{j=1}^s w_{ij}
 =\prod_{i=1}^h\frac{\delta_i(0)}{\delta_i(s)}=[D_h].
\]
Hence $g(D_h)=[D_h]$ and by symmetry $g(E_j)=[E_j]$ for every $j$.
We find the chains by two-colouring the incomparability graph of the
distinct $A_i$. Testing the at most $rs$ sets $G_{i-1,j-1}\ne V$
takes polynomial time, counting all occurrences in the original lists.
\end{proof}

\section{A Tape Transition as a Prefix Replacement}\label{app:machine}

For a tape symbol $c$ we write $\widehat c=c$, whereas
$\widehat{\bot}$ denotes the blank. With state $\gamma$ and left and
right tops $a,b$, respectively, the machine reads $\widehat b$.
If the transition at $(\gamma,\widehat b)$ changes the state to
$\gamma'$ and writes $d$, the rule replaces $B=(\gamma,a,b,\epsilon)$
by $B'=(\gamma',u,v,\iota)$. Here $\iota$ uniquely identifies
$(\gamma,a,b)$. To retain a bottom marker when it supplies a blank,
put $\operatorname{keep}(\bot)=\bot$ and
$\operatorname{keep}(c)=\epsilon$ for each tape symbol $c$.
The new tape prefixes are
\[
  \begin{array}{c|cc}
    \text{motion}&u&v\\ \hline
    \text{right}&da&\operatorname{keep}(b)\\
    \text{left}&\operatorname{keep}(a)&\widehat a d\operatorname{keep}(b)\\
    \text{stay}&a&d\operatorname{keep}(b)
  \end{array}\,.
\]
On a right move the written cell becomes the new left top. On a left
move the old left top becomes the symbol read, followed by the written
cell.

\section{Restrictions on the Queries}\label{app:restrictions}

\subsection{Junction trees}\label{app:two}

\begin{proof}[Proof of Corollary~\ref{cor:two}]
Write a right factor on three or more columns as $[abS]$.
For a fresh column $Y$, replace it by $[YS][ab]$ and multiply
the left side by $[abY]$. Projecting away $Y$ preserves total
uniformity since every old row has the same number of extensions.
By~\eqref{eq:rules},
\[
 [YS]\le [abSY]=[abS]\degc(Y\mid abS)
             \le [abS]\frac{[abY]}{[ab]} .
\]
Hence validity is preserved. Conversely, taking $Y=(a,b)$ makes
both inequalities equalities and preserves total uniformity,
since projecting onto $Y$ has the same effect as projecting onto
$a,b$ together. Each replacement reduces
$\sum_j\max\{|B_j|-2,0\}$ by one, so eventually $|B_j|\le2$ for all $j$.

A column in neither list gives the centre and each arm a private
variable. We can project it away or give it a constant value.
Every variable of the star outside the centre belongs to just one
arm and has all its neighbours in that arm's $\mathsf R$-atom.
Thus each clique of the star lies in an $\mathsf R$-atom, and the private variables
make these atoms maximal. Join the arms to the centre and attach
the cliques of the independent atoms as leaves. Adjacent cliques
share at most two variables, and both queries remain acyclic
by Section~\ref{sec:pair}.
\end{proof}

\subsection{A single binary relation}\label{app:binary}

\begin{proof}[Proof of Corollary~\ref{cor:binary}]
We encode a fact by edges of a binary relation $\mathsf{E}$ from a fact
vertex to argument positions and from positions to data values.
We give position $j$ colour $j$ up to the largest arity, then assign
distinct larger integers to the relation symbols and the data role.
Fix an integer $\ell\ge3$ larger than every colour. The marker of colour $i$
at a variable $u$ consists of two directed cycles of lengths $\ell$
and $\ell+i$ meeting only at $u$, with all other variables fresh.
For each $b$-ary relation symbol $\mathsf R$ of the original schema
we replace each occurrence of $\mathsf{R}(x_1,\ldots,x_b)$ as follows.
Use a fresh variable $z$ with the marker for $\mathsf{R}$. At position $j$ add
$\mathsf{E}(z,t_j)\wedge\mathsf{E}(t_j,x_j)$ with $t_j$ fresh, marking $t_j$
by $j$ and $x_j$ by the data colour. Even repeated arguments
receive separate markers. This gives constant-free Boolean CQs
$\widehat q,\widehat p$ over $\mathsf{E}$.

Let $G_{\mathsf{R}}$ be the replacement conjunction with distinct argument
variables as its head. For a finite $\mathsf{E}$-instance $J$ the bag
$I_J(\mathsf{R}(\mathbf a))=G_{\mathsf{R}}(J,\mathbf a)$ is finite, since every data
variable occurs in an edge. Repeated arguments select diagonal
entries. Once the original variables are fixed, the fresh variables
of distinct occurrences can be summed out independently, giving
\[
              \widehat q(J)=q(I_J),\qquad \widehat p(J)=p(I_J).
\]
In particular, bag-bag containment of the original pair implies both
containments for the new pair. Even when $J$ is a set instance,
$I_J$ may be a bag.

Conversely, encode a finite set instance $I$ by a set instance $J$
with one vertex per fact, one per argument of each fact and one
shared vertex per value. Connect them as above, attaching one
private pair of cycles of the appropriate colour at each vertex.
A closed walk lies in one pair, since every edge outside the cycles
advances from fact to position or from position to value. Since $i<\ell$, both
required lengths lie in $[\ell,2\ell)$, too short to traverse two cycles.
Each internal vertex lies on just one cycle and has a unique
successor. Only the common vertex supports both lengths, with a
unique traversal of each. Thus every marker has a unique extension
at precisely the intended vertices. Each fact vertex fixes its positions
and values. Since $I$ is a set instance, each tuple of a given relation
has just one such vertex, so $I_J=I$ up to renaming.

On a non-halting input, $\widehat q(J)\le\widehat p(J)$ for every
finite bag $J$ by containment on $I_J$. On a halting input, encoding
the set witness $I$ from the proof of Theorem~\ref{thm:main} gives
$\widehat q(J)=q(I)\ge 2p(I)=2\widehat p(J)>0$ on a set instance $J$.
The upper bound follows by enumerating finite instances.
\end{proof}

\end{document}